\documentclass[11pt]{article}
    \usepackage[margin=1in, right=1in]{geometry}
    \usepackage[parfill]{parskip}
    \usepackage[utf8]{inputenc}
    \usepackage{amsmath,amssymb,amsfonts,amsthm,booktabs,caption,bbm}
    \usepackage[hyphens]{url}
    \usepackage{graphicx}
    \usepackage{xcolor}
    
    \usepackage{natbib}
    \usepackage{enumitem}

    \usepackage{authblk}
    \usepackage[british]{babel}

    \usepackage[breaklinks, colorlinks=true, citecolor=black, urlcolor=blue, linkcolor=black]{hyperref}

    \newcommand{\myE}{\mathbb{E}}
    \newcommand{\myP}{\mathbb{P}}
    \newcommand{\cF}{\mathcal{D}}
    \newcommand{\cX}{\mathcal{X}}
    \newcommand{\Cov}{\mathrm{Cov}}

    \newcommand{\relS}[1][S]{\mathsf{Rel}#1}
    \newcommand{\crelS}[1][S]{\mathsf{c}\relS[#1]}
    
    \newcommand{\distr}[1]{#1}
    \newcommand{\vect}[1]{\boldsymbol{ #1 }}
    \newcommand{\mrelS}[1][S]{\mathsf{m}\relS[#1]}
    \newcommand{\gmrelS}[1][S]{\mathsf{g}\relS[#1]}
    
    \renewcommand{\AE}{\mathsf{AE}}
    \newcommand{\SE}{\mathsf{SE}}
    
    \newcommand{\logS}{\mathsf{logS}}
    \newcommand{\CRPS}{\mathsf{CRPS}}
    \newcommand{\BS}{\mathsf{BS}}

    \newcommand{\RAE}{\relS[\AE]}
    
    \newcommand{\APE}{\mathrm{APE}}

    \newcommand{\one}{\mathbbm{1}}
    \newcommand{\Norm}{\mathcal{N}}
    \newcommand{\Beta}{\operatorname{Beta}}
    \newcommand{\Med}{\operatorname{Med}}    

    \newcommand{\mXB}[1][n]{\mathsf{m}_{#1}^{X,B}}
    \newcommand{\muXB}{\mu^{X,B}}
    \newcommand{\muBX}{\mu^{B,X}}

    \newcommand{\gXB}[1][n]{\mathsf{g}_{#1}^{X,B}}
    \newcommand{\gammaXB}{\gamma^{X,B}}
    \newcommand{\gammaBX}{\gamma^{B,X}}

    \newcommand{\cXB}[1][n]{\mathsf{c}_{#1}^{X,B}}
    \newcommand{\kappaXB}{\kappa^{X,B}}
    \newcommand{\kappaBX}{\kappa^{B,X}}

    \DeclareMathOperator*{\argmin}{arg\,min}

    \newcommand{\dd}{\: \mathrm{d}}

    \theoremstyle{remark}
    \newtheorem{theorem}{Theorem}
    \newtheorem{example}{Example}
     \newtheorem{proposition}{Proposition}
     \newtheorem{corollary}{Corollary}
     \newtheorem{remark}{Remark}
     
     \newtheorem{lemma}{Lemma}

     \setlist[enumerate,1]{label={(\alph*)}}

\begin{document}

\title{Average first, then normalise: Pitfalls of relative scores in forecast evaluation}

\author[1,5]{Marc-Oliver Pohle\thanks{The first two authors contributed equally.}}
\author[2,5]{Johannes Resin$^{*}$}
\author[3,5]{Sebastian Lerch}
\author[4,5]{Johannes Bracher}

\affil[1]{University of Wuppertal, Schumpeter School of Business and Economics}

\affil[2]{Karlsruhe Institute of Technology, Institute of Stochastics}

\affil[3]{Marburg University, Department of Mathematics and Computer Science}

\affil[4]{Karlsruhe Institute of Technology, Institute of Statistics}

\affil[5]{Heidelberg Institute for Theoretical Studies, Computational Statistics Group}

\affil[ ]{\small

\textit{E-mail: }
\texttt{\href{mailto:pohle@uni-wuppertal.de}{pohle@uni-wuppertal.de}},
\texttt{\href{mailto:johannes.resin@kit.edu}{johannes.resin@kit.edu}},
\texttt{\href{mailto:sebastian.lerch@uni-marburg.de}{sebastian.lerch@uni-marburg.de}},
\texttt{\href{mailto:johannes.bracher@kit.edu}{johannes.bracher@kit.edu}}
}

\maketitle

\begin{abstract}
Relative scores of the form $S(x, y)/S(b, y)$, where $x$ is a prediction, $b$ is a baseline forecast, $y$ is the observation, and $S$ is some scoring or loss function, are an intuitive way of judging relative predictive performance. In this paper, we provide a detailed analysis of the statistical and decision-theoretic properties of relative scores. Considering both probabilistic and point forecast settings, we uncover two major drawbacks of mean relative scores. Firstly, they give an unfair advantage to
the baseline, which especially in point forecasting can be drastic. Secondly, they distort the incentives for forecasters and encourage hedging, meaning that forecasters
have no incentive to report their forecasts truthfully. Geometric rather than arithmetic averaging largely avoids favouring the baseline model, but may lead to even stronger distortion of the incentives. We show that so-called collective relative scores (ratios of average scores) are more suitable in both respects and recommend them for practical use. We illustrate our findings in an application to daily returns of the German stock market index DAX.
\end{abstract}

\newline

\section{Introduction}

Comparative evaluation of forecasting methods is a ubiquitous problem. \textit{Consistent scoring functions} \citep{gneiting2011} and \textit{proper scoring rules} \citep{gneiting2007proper} are established and theoretically well-founded tools to evaluate point and probabilistic predictions, respectively. Probabilistic forecasts come in the form of cumulative distribution functions (CDFs), while point forecasts include predictive means, medians and quantiles. Average scores over an evaluation sample of forecast-observation pairs are then computed to assess overall forecast accuracy and rank forecasting methods.

Average scores can be hard to interpret, as whether a given value represents good or poor performance is context-dependent and hard to judge without appropriate standards of comparison. In past collaborations with practitioners from various disciplines, we have therefore observed a temptation to standardise each individual score of a forecaster with the score of a \textit{baseline} or \textit{benchmark method} on the same task. The most prominent example of such a \textit{relative score} is the \textit{relative absolute error} (RAE; \citealt{armstrong1992, hyndman2006}),
\begin{equation}
    \RAE_b(x, y) = \frac{|x - y|}{|b - y|}.\label{eq:rae}
\end{equation}
Here, $x$ is a point prediction, $y$ is the observed value and $b$ is a baseline prediction.
The mean relative absolute error is particularly popular in business forecasting \citep{hyndman2006}.
Widely used software libraries such as SAS \citep{SAS2026} and sktime \citep{sktime2026} include ready-made functions to compute relative absolute errors.  Related measures for probabilistic forecasts have recently been used in prominent prediction challenges. In the \textit{ECMWF AI Weather Quest} forecasting challenge \citep{ECMWF2026}, one of two weekly leader boards appears to be based on \textit{individual ranked probability score (RPS) skill scores}.
Similarly, the evaluation dashboards of the disease forecasting platform \textit{RespiCast} \citep{RespiCast} run by the European Centre for Disease Prevention and Control (ECDC) display relative scores based on the weighted interval score (WIS).\footnote{As of October 2026, we note that for \textit{RespiCast} the exact quantity displayed is $-\log[\mathrm{WIS}(F, y) / \mathrm{WIS}(B, y)]$.}

In this paper, we discuss two ways of using relative scores. Firstly, individual relative scores are sometimes used as standardised performance measures on individual prediction tasks and plotted to track performance differences, e.g., over time. We argue that such analyses should be taken with a large pinch of salt as individual relative scores tend to be highly noisy. Secondly, arithmetic or geometric mean relative scores are supposed to summarise relative performance over an evaluation sample, with values below and above one representing improved and decreased performance, respectively. As these averages are unitless, they can subsequently be aggregated across different prediction problems (such as different time series). This is particularly relevant in forecasting challenges \citep{hyndman2020} where performance across many different settings needs to be assessed. Our main focus is on the second use case of relative scores, which we show to be seriously flawed. Generalising findings currently scattered across the literature, we develop two complementary arguments against the use of such aggregated relative scores.

Firstly, forecast evaluation may serve to uncover and quantify differences in predictive ability between models or forecasters. Average (relative) scores then serve as estimators of these differences and should be consistent (in the usual statistical sense) and unbiased for relevant population quantities.
We demonstrate that this is not the case for arithmetic average relative scores, which are often highly unstable, and even in cases where they converge for large sample sizes, are not well-behaved. Rather, they give an unfair advantage to the baseline model compared to its competitors. Geometric averaging of relative scores \citep{armstrong1992} avoids this issue if the evaluation sample is sufficiently large, but does not target a well-motivated estimand and may not be well-defined in certain settings.

Our second argument is based on the idea that (relative) scores reflect the loss in utility a forecaster suffers from a given combination of forecast and observed outcome. This notion underlies much of modern scoring theory, which assumes that forecasters aim to minimise this loss in expectation. For proper scoring rules and consistent scoring functions, the resulting incentives are aligned with truthful forecasting.
However, generalising work by \cite{murphy1973} and building on arguments from \cite{gneiting2011} and \cite{gneitingranjan2011}, we demonstrate that relative scores generally do not preserve these incentives.
Possibilities for \textit{hedging} arise, where forecasters are incentivised to deviate from their actual beliefs about the future to game the scoring mechanism. This shortcoming affects both arithmetic and geometric mean relative scores.

We consequently recommend avoiding both arithmetic and geometric average relative scores. Instead, we echo \citeauthor{murphy1973}'s (\citeyear{murphy1973}) recommendation of \textit{collective relative scores} (or, in his framework, \textit{collective skill scores}). These are based on ratios of averages rather than averages of ratios, such as the collective relative absolute error given by
$$
\text{cRelAE}_{\vect{b}} (\vect{x},\vect{y})= \frac{\frac{1}{n}\sum_{i = 1}^n |x_i - y_i|}{\frac{1}{n}\sum_{i = 1}^n |b_i - y_i|}.
$$
Collective relative scores are consistent estimators of meaningful population quantities, and we demonstrate them to provide an asymptotically consistent scoring mechanism (in the decision-theoretic sense). If a sufficiently large evaluation sample is available, collective relative scores thus are favourable from both statistical and decision-theoretic perspectives. Our results hence justify current practice in various fields. In meteorology \citep{Wilks2011} and infectious disease forecasting \citep{cramer2022}, collective relative RPS and WIS (or their equivalent skill score variants) are widely used, despite some notable exceptions.
In finance and hydrology, collective squared error skill ($1-\text{cRelSE}$) is extremely popular, and referred to as out-of-sample $R^2$ \citep{Campbell2007} and Nash-Sutcliffe Efficiency \citep[NSE;][]{Nash1970}, respectively.

We illustrate the practical relevance of our findings in several running examples throughout the paper and in a case study on predictions of returns of the German stock market index DAX. Notably, we show that a naive benchmark can beat the GARCH model \citep{Bollerslev1986}, the workhorse model for return volatility prediction, when comparing probabilistic forecasts by average relative scores.
Replication code for both the running examples and the case study is available at \url{https://github.com/resinj/replication_relative_scores}.

The remainder of this article is structured as follows. Section \ref{sec:central_concepts} introduces a generalised notion of consistency for scoring functions (including proper scoring rules), as well as relative scores, skill scores, and the corresponding aggregation methods more formally. In Section \ref{sec:advantage}, we analyse the statistical properties of aggregated relative scores. In particular, we establish and illustrate that average relative scores strongly favour the baseline. Section \ref{sec:incentives} studies the incentives these scores create for forecasters, and the resulting potential for hedging. In Section \ref{sec:application}, we illustrate our results comparing prediction methods for financial returns, where average relative scores lead to clearly flawed conclusions. 
Section \ref{sec:discussion} concludes with a discussion.

\section{Background}
\label{sec:central_concepts}

\subsection{Formal setting}
\label{sec:setting}

We consider the prediction target $Y$ to be a real-valued random variable, and we denote realisations of $Y$ by the lowercase variable $y$. A forecaster issues a prediction $x$ based on a---possibly implicit---probability distribution $G$ that represents the forecaster's \textbf{g}enuine belief about $Y$.
We use $x$ to denote a generic prediction, which could be a single point prediction, a vector (e.g., multiple quantiles) or a full predictive distribution. We sometimes use $F$ to denote the \textbf{f}orecast distribution instead of $x$ to highlight that we are dealing with a predictive distribution. Note that forecasters may choose to issue a forecast $F$ that differs from their genuine belief $G$.
In addition, we assume that there is a baseline forecast, which we denote by $b$ for a generic prediction, and  $F_B$ for a distribution. We overload notation and identify distributions with their cumulative distribution function (CDF).

While for many of our arguments, it suffices to consider fixed predictions $x$ and $b$, some require the prediction space setting from \citet{Gneiting2013}. We then assume that the forecast is based on information encoded by a random vector $\vect{Z}$.
In the prediction space setting, the forecast and potentially the baseline are themselves random variables, which we denote by $X$ and $B$.
This setting enables us to model changes in forecasts across instances, and thus study the stochastic behaviour of the forecaster's scores.
The following setting illustrates these ideas and will serve as a running example.

\begin{example} 
\label{ex:stylized_intro}
Let $Y = Z + \varepsilon$ with $Z, \varepsilon \stackrel{\text{iid}}{\sim} \Norm(0,1)$, where $\Norm(\mu,\sigma^2)$ denotes a normal distribution with mean $\mu$ and variance $\sigma^2$.
Suppose the forecaster observes $Z$ and knows the data generating process. The belief distribution $G = \Norm(Z,1)$ thus matches the conditional distribution of $Y$ given $Z$. A truthful forecaster would then issue $F = G$ as a probabilistic forecast, while a natural point forecast may be $X = Z$.
As a baseline, we may consider the marginal distribution $F_B = \Norm(0,2)$ of $Y$ and its mean or median $B = 0$. 
\end{example}

\subsection{Consistent scoring functions and proper scoring rules}
\label{sec:proper_consistent}

\subsubsection{Definition}

In the spirit of \citet{gneiting2011}, we assume that forecasters tailor their prediction to a negatively oriented scoring function and that predictions ought to admit an interpretation as a property of the underlying belief distribution (e.g., its mean). These properties are formalised by a (statistical) functional $T$ that maps probability distributions in some appropriate domain $\cF$ (e.g., all distributions with finite mean) to a particular property in the codomain $\cX$ (e.g., the real numbers). 
We adopt a general perspective \citep{pohle2020, fissler2021forecast}, where functionals may map a distribution to a single value, a vector, or the distribution itself. A scoring function $S$ is \emph{consistent} for a functional $T$ if the inequality
\begin{equation}
\mathbb{E}_{Y\sim\distr{G}}\big[S (T(\distr{G}), Y) \big] \leq \mathbb{E}_{Y\sim\distr{G}}\big[S(x, Y)\big]
\label{eq:consistency}    
\end{equation}
holds for all distributions $G \in \cF$ and all possible predictions $x \in \cX$, and it is \emph{strictly consistent} if in addition equality in \eqref{eq:consistency} holds only if $x = T(\distr{G})$.

Consistency ensures that forecasters have no incentive to deviate from their true belief\/ $T(G)$, which optimises their score in subjective expectation. Consistent scoring functions thus \emph{elicit} the forecaster's genuine belief and encourage honest forecasts \citep{Savage1971}. For a more detailed discussion of the forecaster's decision problem, we refer to Section \ref{sec:incentives}. 
Notably, the above definition encompasses both the traditional definition of (strictly) consistent scoring functions for single-valued point forecasts \citep{gneiting2011} and (strictly) \emph{proper scoring rules} for distributional forecasts \citep{gneiting2007proper}.
The latter arise as a special case when $T$ is the identity, i.e., when $T(G) = G$.

\subsubsection{Examples of common scoring functions}
\label{subsec:common_scoring_rules}

Popular scoring functions for point forecasts include the absolute error $\AE (x,y) = |y-x|$ and the squared error $\SE (x,y) = (y-x)^2$, which are consistent for the median and mean, respectively. The absolute error generalises to the \emph{asymmetric piecewise linear scoring function} or \emph{quantile score}, which is consistent for quantiles; see \citet{gneiting2011} for details and further examples.

A prominent proper scoring rule for probabilistic forecasts in the form of a predictive density or probability mass function (pmf) $f$ is the \textit{logarithmic score}
$\logS(f, y) = -\log f(y).$
It yields an infinite score if $f(y) = 0$ and negative values if the density $f(y)>1$, which makes it unsuitable for use in relative scores. 
Instead, we focus on the \emph{continuous ranked probability score}, which can be seen as a probabilistic generalisation of the absolute error. For a predictive CDF $F$, it is defined as
\begin{equation} \label{eq:CRPS}
\CRPS(\distr{F}, y) = \int_{-\infty}^\infty [\distr{F}(x) - \one(x \geq y)]^2 \dd x,
\end{equation}
where $\one(\cdot)$ denotes the indicator function.
The closely related weighted interval score \citep{Bracher2021} is commonly used to evaluate predictions in the form of a vector of quantiles, bridging the gap between single point forecasts and full distributions.

When the target of interest is the (non-)occurrence of a binary event with $Y$ taking values 0 or 1, the predictive probability $p_\distr{F} = F(Y = 1)$ can be assessed using the \emph{Brier score},
\begin{equation} \label{eq:Brier_score}
\BS(p_F,y) = (p_F-y)^2,
\end{equation}
which is simply the squared error in this setting. For further examples and details on proper scoring rules, we refer to \citet{gneiting2007proper} and \citet{Waghmare2025}.

\subsubsection{Aggregating scores}

Individual scores are usually too noisy to draw valid conclusions on the predictive ability of different models.
Forecast performance therefore needs to be assessed on a larger evaluation sample consisting of $n$ forecast and observation pairs, which we collect in vectors $\vect{x} = (x_i)$ and $\vect{y} = (y_i)$. Analogously, we use $\vect{b} = (b_i)$ to denote the baseline predictions. The canonical way of aggregating the \emph{individual} scores $S(x_i, y_i)$ is the arithmetic average
\begin{equation} \label{eq:average_score}
\overline{S}(\vect{x}, \vect{y}) = \frac1n \sum_{i = 1}^n S(x_i,y_i),
\end{equation}
see again Section \ref{sec:incentives} for the decision-theoretic background. In the prediction space setting and under standard assumptions, it converges to the expected score $\myE[S(X,Y)]$ as $n$ increases, making it a natural estimator of overall predictive ability. Comparisons can then be drawn to the average baseline score $\overline{S}(\vect{b}, \vect{y})$, with statistical inference readily available based on \citet{DM95} tests or confidence bands \citep{Pohle2026uncertainty}.

\begin{example} \label{ex:individual_scores}

\begin{figure}
    \centering
    \includegraphics[width=0.5\linewidth]{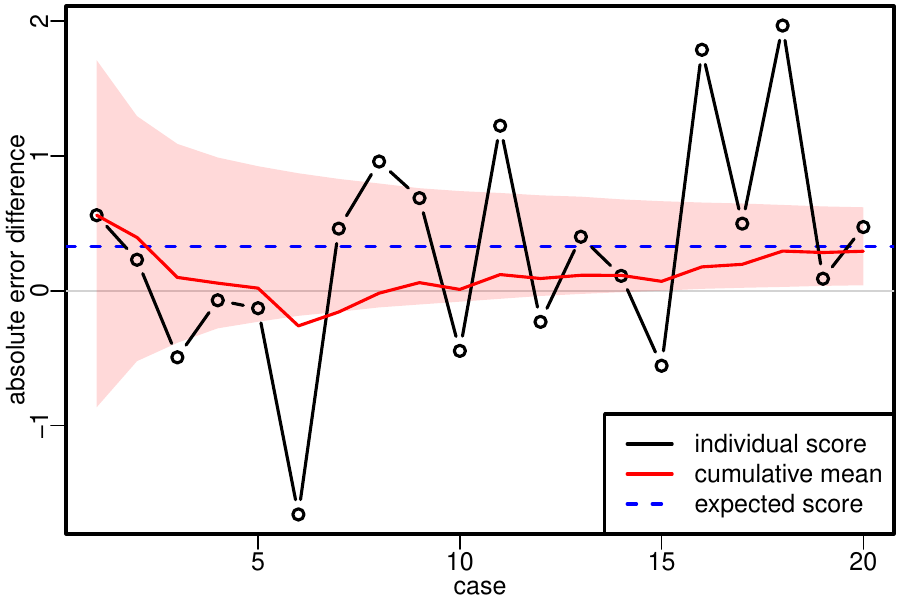}
    \caption{Simulation of individual score differences (black) along with cumulative mean differences (red) as the number of forecasts in the evaluation sample increases in the setting of Example \ref{ex:individual_scores}. The horizontal dashed line (blue) marks the true expected score difference between baseline and forecaster. To illustrate sampling variability in small samples, the red band captures the central 90\% of cumulative mean score differences in $N = 10,000$ simulation runs.}
    \label{fig:individual}
\end{figure}

Consider the data generating process from Example \ref{ex:stylized_intro}.
To illustrate the erratic behaviour of individual scores, we draw independent triples $(x_i = z_i, b_i = 0, y_i)$ and compute the absolute error differences $\AE(b_i,y_i) - \AE(x_i,y_i)$.
Figure \ref{fig:individual} shows the sampled individual differences along with the cumulative arithmetic average as the sample size $n$ increases. Despite the forecaster in theory having superior predictive ability with an expected absolute error difference of 0.330 (see Appendix \ref{sec:calculations_for_example} for details), multiple individual scores favour the baseline. For small $n$, the underlying performance difference cannot be discerned reliably, and it takes a fair number of iterations for the average absolute error difference to stabilise.
\end{example}

\subsection{Relative scores and skill scores}
\label{subsec:def_rel}

\subsubsection{Individual relative scores}

We generalise the relative absolute error in \eqref{eq:rae} to arbitrary non-negative, finite scoring functions $S$ by defining the \emph{relative} score with respect to a baseline prediction $b$ as 
\begin{equation} \label{eq:rel_score}
\relS_b(x, y) = \begin{cases}
    \frac{S(x, y)}{S(b, y)},&\mathrm{if } \ S(b, y) > 0,\\
    1,&\mathrm{if } \ S(b, y) = 0 = S(x, y),\\
    \infty,&\mathrm{if } \ S(b, y) = 0 < S(x, y).
\end{cases}
\end{equation}
We sometimes use the fraction $S(x, y)/S(b, y)$ to denote a relative score, tacitly adopting the above conventions. 
For this ratio to make sense, the scores $S(\cdot, y)$ need a meaningful origin at zero \citep[cf.][Appendix A]{Pohle2026uncertainty}. 
We therefore focus on non-negative scoring functions where irrespective of the outcome $y$, the lowest possible score is zero (usually achieved by $x = y$ or a predictive distribution $F$ putting all mass on $y$). This assumption is fulfilled by all scores used in this paper, but not, for example, by the logarithmic score.
Relative scores are non-negative with zero representing a perfect relative score, and a relative score below 1 often being interpreted as indicating improved realised performance in a specific instance.
Naturally, individual instances of relative scores also suffer from high variability, and thus cannot yield meaningful conclusions about underlying differences in predictive ability without aggregation.

In probabilistic forecasting, \textit{individual skill scores} \citep{murphy1973} of the form
$$
1 - \relS_b(x,y)
$$
serve the same purpose as relative scores, but with flipped orientation.
These skill scores are less than or equal to a perfect skill score of 1.
In what follows, we focus on the relative score form \eqref{eq:rel_score} as it preserves the negative orientation of the underlying scoring functions and lends itself better to aggregation via geometric averaging.
All arguments and results carry over to the respective skill scores when accounting for the change in orientation.

\subsubsection{Aggregating relative scores}
\label{subsubsec:aggregated_relative_scores}

To overcome the high variability of individual relative scores, various aggregate measures of relative performance have been proposed.
Here, we consider three such aggregate measures (deferring a fourth, the median, to Appendix \ref{sec:medianRAE}). We write
\begin{equation}
\mrelS_{\vect{b}}(\vect{x}, \vect{y}) = \frac{1}{n} \sum_{i = 1}^n \relS_{b_i}(x_i, y_i),
\label{eq:average_relS}    
\end{equation}
for the arithmetic average of individual relative scores. 

While geometric averages are a non-standard way of aggregating forecast evaluation scores, they are often considered a natural way of aggregating ratios \citep{Fleming1986}. The geometric average
\begin{equation}
\gmrelS_{\vect{b}}(\vect{x}, \vect{y}) = \left[\prod_{i = 1}^{n} \relS_{b_i}(x_i, y_i)\right]^{1/n} = \exp\left(\frac1n \sum_{i = 1}^n \log S(x_i,y_i) - \log S(b_i,y_i)\right)
\label{eq:geom_average}
\end{equation}
has therefore become a popular alternative to the arithmetic-mean relative score \citep{armstrong1992,swanson2000, Davydenko2016}. Here, the second part of the equation highlights the close connection to average log-transformed scores.
We note that if any of the individual scores are zero, the geometric average will also be zero, rendering it useless in discrete point forecast settings, where scores of zero are likely.
Moreover, if both zero and infinite relative scores occur, the geometric average is not well-defined, and there is no canonical convention to evaluate such a product.

Following \cite{murphy1973}, we define the \textit{collective} relative score as
\begin{equation}
\crelS_{\vect{b}}(\vect{x}, \vect{y}) = \frac{\sum_{i = 1}^n S(x_i, y_i)}{\sum_{i = 1}^n S(b_i, y_i)},\label{eq:crelS}    
\end{equation}
adopting the same conventions as in \eqref{eq:rel_score}. Clearly, the collective relative score is \textit{not} a function of the $n$ individual relative scores. The corresponding collective skill score $1 - \crelS_{\vect{b}}(\vect{x}, \vect{y})$ measures the relative improvement over the benchmark in terms of average scores and is routinely used in the meteorological literature \citep{Wilks2011}.

\section{Statistical properties of relative scores}
\label{sec:advantage}

\subsection{Arithmetic average relative scores}
\label{subsec:expected_relative_scores}

\subsubsection{Infinite expected relative scores}

To meaningfully estimate an underlying performance difference from sets of predictions $\vect{x}$ and $\vect{b}$, $\mrelS_{\vect{b}}(\vect{x}, \vect{y})$ from \eqref{eq:average_relS} needs to converge with increasing sample size. However, convergence is not generally ensured, as especially in point forecast settings expected relative scores are often infinite.
The following example illustrates this flagrant issue.

\begin{example}\label{ex:empirical_divergence} \sloppy

\begin{figure}
   \centering
   \includegraphics[width = 0.5\textwidth]{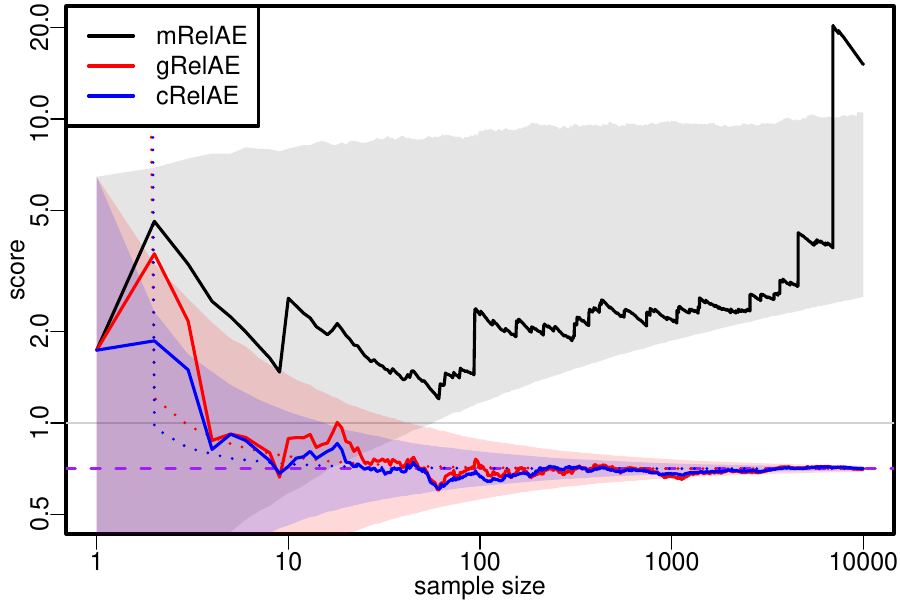}
   \caption{Simulation of mean relative absolute error (black) as the number of forecasts in the evaluation sample increases in Example \ref{ex:empirical_divergence}. We moreover show corresponding trajectories for geometric mean relative error (red) and collective relative score (blue). These are discussed in continuations of Example \ref{ex:empirical_divergence} in Sections \ref{subsec:inference_geometric_mean} and \ref{subsec:inference_collective}. The dotted lines show expected geometric mean (red) and collective (blue) relative scores as a function of the sample size $n$, while the dashed purple line corresponds to the shared population limit as $n \longrightarrow \infty$.  The black (mean relative error), red (geometric mean relative error) and blue (collective relative score) bands show the central 90\% of estimates in $N = 10,000$ simulation runs.}
   \label{fig:empirical_divergence}
\end{figure}

In the point forecast setting of Example \ref{ex:stylized_intro}, the relative absolute error $\RAE_{b = 0}(X = Z,Y)$ follows a folded Cauchy distribution (see Appendix \ref{sec:calculations_for_example}).
This implies
\[\mathbb{E}[\RAE_0(X, Y)] = \infty,\]
despite $X = Z$ clearly being a superior strategy compared to the uninformative forecast $B = 0$.
To illustrate the empirical behaviour of the resulting average relative scores, we draw independent pairs $(z_1, y_1), \dots, (z_n, y_n)$ as in Example \ref{ex:individual_scores}. Figure \ref{fig:empirical_divergence} shows that occasional individual relative scores with denominator close to zero result in striking increases of the arithmetic average, which thus fails to converge to a finite expectation. The figure shows that this is avoided by the geometric and collective aggregation methods (details to be discussed in the following subsections).
\end{example}

A similar example has been discussed by \citet{hyndman2006}, who note the occurrence of infinite \textit{variances} for the relative absolute error and also caution against undefined means in relative error measures.
The following result shows that an infinite mean necessarily occurs as long as individual baseline scores can become arbitrarily small.

\begin{proposition}\label{proposition:infinite}
    Let $x$ and $b$ be fixed point forecasts, and suppose $Y$ follows a distribution $G$. In addition, assume that the scoring function $S$ satisfies $S(x', y) = 0$ if, and only if, $x' = y$.
    If either 
    \begin{enumerate}
        \item $G$ is a discrete distribution with $G(\{b\}) > 0$, or
        \item $G$ is a continuous distribution with continuous density $g$ such that $g(b) > 0$, the function $S(b,\cdot)$ is Lipschitz-continuous at $b$,
        and the function $S(x,\cdot)$ is monotonically decreasing on $(-\infty,x)$ and monotonically increasing on $(x,\infty)$,
    \end{enumerate}
    then the expected relative score is given by
    \[
        \mathbb{E}_{Y\sim G}[\relS_b(x,Y)] = \begin{cases}
            1,& \text{if } \ x = b,\\
            \infty,& \text{otherwise.}
        \end{cases}
    \]
\end{proposition}

The assumptions on the score $S$ are fulfilled by many common scoring functions for point forecasts, such as the squared error, the absolute error, and the quantile score. We prove a more general statement in Appendix \ref{sec:proofs} (Proposition \ref{proposition:extended}) and note that the results extend to the stochastic prediction space setting as long as the conditions are satisfied with positive probability.
As a practical consequence of Proposition \ref{proposition:infinite}, we highlight that the forecaster has to echo the baseline to avoid an infinite expected relative score. We expand on this observation in Section \ref{sec:incentives}, where we study the incentives created by relative scores in detail.

\subsubsection{Advantage of the baseline in finite expected relative scores}
\label{subsec:basic_asymmetries}

We next turn to settings with finite expected relative scores. These are common in probabilistic forecasting, as proper scores obtained by baseline forecasts with positive variance cannot get arbitrarily close to zero.
However, as illustrated by the following example, even in these settings the baseline model enjoys an unjustified advantage over its competitor.

\begin{example}
\label{ex:asymmetry}
Consider the probabilistic setting from Example \ref{ex:stylized_intro}, but with the baseline $F_{\widetilde B} = \Norm(\varepsilon, 1)$, that is, the conditional distribution of $Y$ given $\varepsilon$. The forecast $F$ and the baseline $F_{\widetilde B}$ are of equal predictive value as both are based on (orthogonal) information that equally contributes to the outcome $Y$.
Nonetheless, the expected relative CRPS (obtained by simulation),
\[
    \myE[\relS[\CRPS]_{F_{\widetilde B}}(F,Y)]
    \approx 1.408 > 1,
\]
clearly favours the baseline.
For reasons of symmetry, the expected score is preserved when the roles of $F$ and $\widetilde B$ as forecast and baseline are interchanged, i.e., we also have $\myE[\relS[\CRPS]_F(F_{\widetilde B},Y)] \approx 1.408$.
\end{example}

The example exposes a general deficiency of relative scores, which is best understood in the prediction space setting. Let $(X_i, B_i, Y_i)$ denote an iid copy of $(X,B,Y)$ for any $i \in \mathbb{N} = \{1,2,\dots\}$. Moreover, denote by $\vect{X}^{(n)} = (X_1,\dots,X_n), \vect{B}^{(n)} = (B_1, \dots, B_n)$, and $\vect{Y}^{(n)} = (Y_1, \dots, Y_n)$ the random vectors containing predictions, baseline, and observations, respectively, for any sample size $n \in \mathbb{N}$. To ease presentation, we introduce the shorthand notation
\[
    \mXB = \mrelS_{\vect{B}^{(n)}}(\vect{X}^{(n)}, \vect{Y}^{(n)}) \quad\text{and}\quad \muXB
    := \mathbb{E}\left[\frac{S(X, Y)}{S(B, Y)}\right].
\]

\begin{proposition}\label{proposition:expectations}
Let  $X$ and $B$ be forecasts taking values in $\cX$, and let $S$ be a non-negative scoring function with domain $\cX \times \mathbb{R}$.
If $\muXB<\infty$, the following statements hold in the iid prediction space setting described above.

\begin{enumerate}
\item The arithmetic average $\mXB[n]$ converges almost surely to $\muXB$.
\item For any $n \in \mathbb{N}$ it holds that $\myE[\mXB[n]] = \muXB$.
\item If $\mathbb{E}[S(X, Y)] > 0$ and $\mathbb{E}[S(B, Y)] > 0$, then the inequality
\begin{equation}
\muXB \geq  \frac{1}{\muBX},
\end{equation}
holds. The inequality is strict unless $\relS_B(X,Y)$ is constant almost surely.
\end{enumerate}
\end{proposition}

Parts (a) and (b) of the proposition establish that $\mXB[n]$ is a consistent and unbiased estimator of the population quantity $\muXB$: provided that the expectation $\muXB$ is finite, the \textit{estimator} $\mXB[n]$ converges to its population limit, and there is no systematic over- or underestimation in finite samples. However, part (c), which follows from Jensen's inequality, uncovers an issue with the \textit{estimand} $\muXB$: the advantage given to the baseline is baked into it and does not wear off even for large sample sizes $n$. When the roles of forecast and baseline are switched, the expected relative score looks more favourable for the new baseline. This may even change the conclusion as to what forecast to prefer, as seen in Example \ref{ex:asymmetry}, where both $\muXB$ and $\muBX$ exceed one. 

We note that the possibility of such flips has been mentioned by \cite{Davydenko2016}, who also make the related observation that arithmetic averaging of collective relative scores across series favours the benchmark. Proposition 2 (c) shows that this is a general consequence of Jensen's inequality, which applies likewise to individual relative scores.

Circling back to the case of infinite expectations, the iid prediction space setting shows that arithmetic average relative scores are particularly problematic in discrete settings. Indeed, if $\myP(S(X,Y) > S(B,Y) = 0) > 0$, the probability
\[
\myP(\mXB[n] <  \infty) = (1 - \myP(S(X,Y) > S(B,Y) = 0))^n
\]
of observing a finite arithmetic average tends to zero as $n$ increases.

\subsection{Geometric mean relative scores}
\label{subsec:inference_geometric_mean}

To study the properties of geometric mean relative scores, we use the analogous notation
\begin{equation} \label{eq:geometric_mean}
    \gXB[n] = \gmrelS_{\vect{B}^{(n)}}(\vect{X}^{(n)}, \vect{Y}^{(n)}) \quad\text{and}\quad \gammaXB 
    := \frac{\exp(\mathbb{E}\{\log[S(X, Y)]\})}{\exp(\mathbb{E}\{\log[S(B, Y)]\})}.
\end{equation}

\begin{proposition}\label{proposition:geometric}\sloppy
    Consider the setting of Proposition \ref{proposition:expectations}. If $\myE\{|\log[S(X, Y)]|\}<\infty$ and $\myE\{|\log[S(B, Y)]|\}<\infty$, the following statements hold in the iid prediction space setting.
    \begin{enumerate}
        \item The geometric average $\gXB[n]$ converges almost surely to $\gammaXB$.
        \item The expectation $\myE[\gXB[n]]$ is non-increasing in $n$ with
        \begin{equation}
            \muXB = \myE[\gXB[1]] \ \geq \ \myE[\gXB[n]] \ \geq \ \myE[\gXB[n+1]] \ \geq \ \gammaXB.
        \label{eq:decreasing_geom}
        \end{equation}
        \item For any $n\in \mathbb{N}$ it holds that
        $$
        \myE[\gXB[n]] \geq \frac{1}{\myE[\mathsf{g}_n^{B,X}]},
        $$
        while the limiting value satisfies 
        $
        \gammaXB =1/\gammaBX.
        $
        The displayed inequality is strict unless $\relS_B(X,Y)$ is constant almost surely.
    \end{enumerate}
\end{proposition}

Part (a) establishes that the geometric average $\gXB$ is a consistent estimator of the population quantity $\gammaXB$. In contrast to the expected arithmetic average $\muXB$, the estimand $\gammaXB$ does not favour the baseline by part (c).
In finite samples, however, the estimator $\gXB$ is biased in favour of the baseline by parts (b) and (c), but the bias decreases monotonically with $n$.

Geometric averages are not suited for discrete settings akin to Proposition \ref{proposition:infinite} (a) with $\myP(S(X,Y) > S(B,Y) = 0) > 0$, as expected geometric averages are either infinite or undefined.
In continuous settings, however, infinite expectations are uncommon for the geometric mean. If $n$ forecasting tasks are evaluated, the geometric mean relative score has infinite expectation only if $\myE[\relS_{B}(X, Y)^{1/n}] = \infty$, which is a stronger requirement than $\myE[\relS_{B}(X, Y)] = \infty$.

\textit{Example \ref{ex:empirical_divergence} (continued).} The expected geometric mean relative absolute error  is (see Appendix \ref{sec:calculations_for_example})
\begin{equation}\label{eq:sec}
    \mathbb{E}[\gmrelS[\AE]_{0}(\vect{X}^{(n)}, \vect{Y}^{(n)})] = \begin{cases} 
        \infty  & \text{if } \ n = 1; \\
        \frac{\cos(\pi/(4n))^n}{\sqrt{2}\cos(\pi/(2n))^n} & \text{otherwise}.
    \end{cases}
\end{equation}
Unlike its arithmetic counterpart, it is hence finite if the sample size exceeds one. A sample path illustrating the convergence of the $\gmrelS[\AE]$ is shown by the solid red line in Figure \ref{fig:empirical_divergence}. Additionally, the expectation from \eqref{eq:sec} is shown by the dotted red line and $\gammaXB = \frac{1}{\sqrt{2}}$ by the dashed purple line.

\subsection{Collective relative scores}
\label{subsec:inference_collective}

Lastly, we address collective relative scores, using the shorthand
$$
\cXB[n] = \crelS_{\vect{B}^{(n)}}(\vect{X}^{(n)}, \vect{Y}^{(n)}) \quad\text{and}\quad \kappaXB = \frac{\mathbb{E}[S(X, Y)]}{\mathbb{E}[S(B, Y)]}.
$$
\begin{proposition}\label{proposition:collective}
    Consider the setting of Proposition \ref{proposition:expectations}. If $0 < \myE[S(B, Y)] < \infty$ and $\myE[S(X,Y)] < \infty$, then the following statements hold in the iid prediction space setting.
    \begin{enumerate}
        \item The collective relative score $\cXB[n]$ converges almost surely to $\kappaXB$.
        \item The inequality
            \begin{equation*}
                \muXB = \myE[\cXB[1]] \ \geq \ \kappaXB
            \end{equation*}
        holds if, and only if,
        \[\Cov(S(X,Y), 1/S(B,Y)) \geq \myE[S(X,Y)](1/\myE S(B,Y) - \myE(1/S(B,Y))).\]
        \item For any $n\in \mathbb{N}$ it holds that
        $$
        \myE[\cXB[n]] \geq \frac{1}{\myE[\mathsf{c}_n^{B,X}]},
        $$
        while the limiting value fulfils 
        $
        \kappaXB =1/\kappaBX.
        $ The displayed inequality is strict unless $\relS_B(X,Y)$ is constant almost surely.
    \end{enumerate}
\end{proposition}

As for the geometric mean, we hence have a consistent estimator for a population quantity that is not skewed in favour of the baseline. For finite samples, part (c) implies that the model serving as the baseline is given an advantage over its competitor.
However, this advantage is more subtle in that it only holds in terms of the two finite-sample expectations $\myE[\cXB[n]]$ and $\myE[\mathsf{c}_n^{B,X}]$, but not with respect to the population quantity $\kappa^{X, B}$. Indeed, the bias of $\cXB[n]$ relative to $\kappaXB$ (or of $\mathsf{c}_n^{B,X}$ relative to $\kappaBX$) can be upward or downward, and its sign may even switch across different values of $n$. For $n = 1$, it depends on the covariance structure of the different scores involved as shown by part (b).

Whereas arithmetic and geometric average relative scores are unsuitable for discrete settings with $\myP(S(X,Y) > S(B,Y) = 0) > 0$, the probability
\begin{equation}\label{eq:prob_coll_score_infty}
    \myP[\cXB[n] < \infty] \geq 1 - \myP(S(B,Y) = 0)^n
\end{equation}
of observing a finite collective score tends to one. Thus, collective scores can be suitable for such discrete settings as long as the population limit $\kappaXB$ is finite (even when the expectations $\myE[\cXB]$ are infinite for all $n$).

\textit{Example \ref{ex:empirical_divergence} (continued).} The collective relative absolute error is given by
$\crelS[\AE]_{\vect{B}^{(n)}}(\vect{X}^{(n)}, \vect{Y}^{(n)}) = \frac{\sum_{i = 1}^n |\varepsilon_i|}{\sum_{i = 1}^n |Y_i|}.$\label{eq:expectation_collective_example}
While this quantity does not follow any standard distribution, convergence of the estimator is illustrated by the solid blue line in Figure \ref{fig:empirical_divergence}. The expectation (as a function of $n$) was obtained numerically and is shown by the dotted blue line, while the dashed purple line represents the population quantity $\kappaXB=\frac{1}{\sqrt{2}}$. Note that in this example it holds that $\kappaXB=\gammaXB$, but as the following example illustrates this is not true in general.

\begin{example} \label{ex:contrary_geom_coll}    

\begin{figure}[t]
        \centering
        \includegraphics[width=0.5\textwidth]{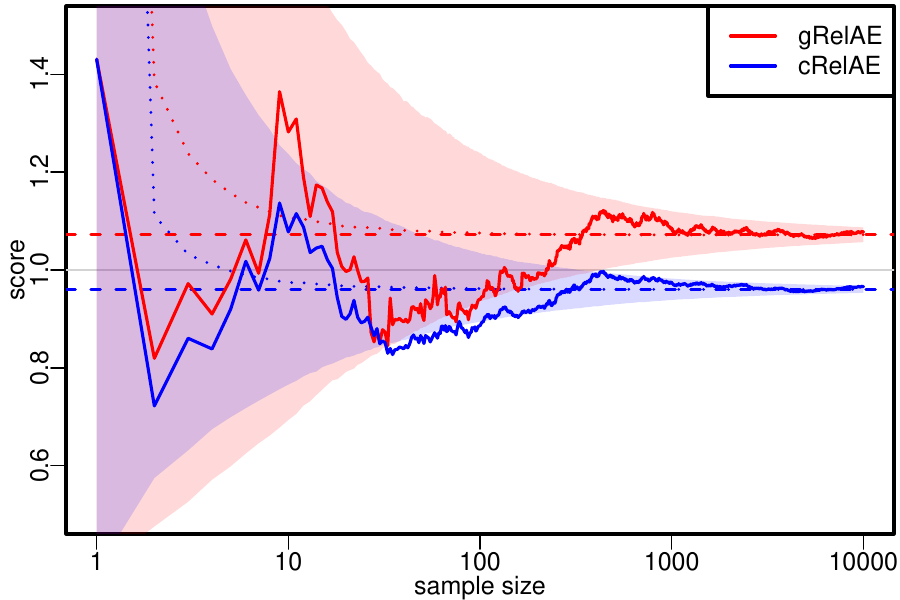}
        \caption{Simulation of geometric mean (red) and collective (blue) relative absolute error as the number of forecasts in the evaluation sample increases in Example \ref{ex:contrary_geom_coll}. The dotted lines show the expected geometric mean (red) and collective (blue) relative scores as a function of the sample size $n$, while the dashed horizontal lines correspond to the population quantities. The red (geometric mean relative score) and blue (collective relative score) bands show the central 90\% of estimates in $N = 10,000$ simulation runs (which were also used to estimate the expectations and population quantities).}
        \label{fig:contrary_geom_coll}
\end{figure}
    
    In the point forecast setting of Examples \ref{ex:stylized_intro}--\ref{ex:empirical_divergence}, we now let the variable $\varepsilon \sim \frac12 \Norm(-2,1) + \frac{1}{2}\Norm(2,1)$ follow a mixture of two normal distributions.
    Then, the population quantities (obtained via simulation) are $\gammaXB \approx 1.072$ and $\kappaXB \approx 0.960$.
    The geometric average hence favours the constant baseline $B = 0$ over the informed forecast $X = Z$, while the collective relative score prefers the informed forecast. Intuitively, the bimodal error distribution of the informed forecast $X = Z$ rarely produces small scores, whereas the baseline scores are more often close to zero, which the logarithm in the population quantity $\gammaXB$ rewards disproportionately. Figure \ref{fig:contrary_geom_coll} illustrates the finite sample behaviour and convergence of the empirical quantities in a simulation of this adapted setting (analogously to Example \ref{ex:empirical_divergence} and Figure \ref{fig:empirical_divergence}).
\end{example}

While the arithmetic mean relative score targets a flawed estimand and is clearly problematic, the question remains whether to use geometric mean or collective relative scores. The population versions $\gammaXB$ of the geometric mean and $\kappaXB$ of the collective relative score both avoid unduly favouring the baseline model.
However, a value of $\gammaXB$ below (above) one is equivalent to a negative (positive) difference between expected \emph{log-transformed} scores. If this is truly the desired criterion, then the score $S$ could be replaced by $\widetilde{S}$ with $\widetilde{S}(x, y) = \log[S(x, y)]$ and a simple difference of the (arithmetic) averages w.r.t.\ $\widetilde{S}$ provides an equivalent criterion (see Eq.\ \eqref{eq:geom_average}).
Supported by Example \ref{ex:contrary_geom_coll} and the subsequent decision-theoretic analysis, the collective relative score provides a more sensible criterion, essentially because $\kappaXB$ below (above) one is equivalent to a lower (higher) expected score than the baseline.

\section{Incentives created by relative scores}
\label{sec:incentives}

At its core, a scoring mechanism presents the forecaster with a decision problem. We briefly outline this problem in the standard setting, where consistent scores are averaged arithmetically as in \eqref{eq:average_score}. 
In this case, a forecaster whose beliefs about the outcomes $\vect{Y} = (Y_1, \dots, Y_n)$ are represented by a multivariate distribution $\vect{G}$ has an incentive to choose predictions $\vect{x}$ that minimise the expectation
\begin{equation} \label{eq:joint_problem_consistent}
         \myE_{\vect{G}} \left[ \overline{S}(\vect{x}, \vect{Y}) \right] 
         = \myE_{\vect{G}}\left[ \frac 1 n \sum_{i=1}^{n} S (x_i, Y_i)\right] = \frac1n \sum_{i=1}^{n} \myE_{G_i}\left[S (x_i, Y_i)\right].
\end{equation}
We call this problem the \emph{finite-sample decision problem}. Even when $Y_1, \dots, Y_n$ are dependent under $\vect{G}$, this reduces to $n$ \emph{individual decision problems} that can be solved independently by finding
\begin{equation}\label{eq:indiv_problem_consistent}
    x_i = \argmin_{x} \myE_{G_i}\left[S (x, Y_i)\right]
\end{equation}
for each $i = 1,\dots,n$, where $G_i$ only characterises the belief about $Y_i$. 
For a consistent scoring function $S$, the individual decision problems \eqref{eq:indiv_problem_consistent} are by definition solved by the true beliefs $T(G_i)$. Notably, the joint belief $\vect{G}$ is not needed to solve \eqref{eq:joint_problem_consistent}, nor does the solution depend on the sample size $n$. In what follows, we will replace $\overline{S}$ by aggregated relative scores to study their incentives. 
When $\overline{S}$ in Problem \eqref{eq:joint_problem_consistent} is replaced by another scoring mechanism, such as arithmetic or geometric mean relative scores, a forecaster may be incentivised to game the score by deviating from their true belief $T(G_i)$. In this case, the scoring mechanism fails to elicit the requested property $T$.
As we shall see, for arithmetic mean relative scores the solution to the finite-sample problem does not depend on the joint belief $\vect{G}$ or the sample size $n$ either, but this is not the case for geometric mean and collective relative scores. Analysis of these two scores requires assumptions about the joint distribution $\vect{G}$ of the $Y_i$, while the dependence on $n$ gives rise to distinct \emph{large-sample decision problems} as $n \rightarrow \infty$ (a distinction that is not needed here yet).

In this section, we assume that the benchmark forecast $b_i$ is known to the forecaster when they issue the prediction $x_i$.
This is a common setting, as in practice baseline forecasts are typically based on either the marginal distribution of the outcome or a simple seasonal or autoregressive time series model, and thus readily available to forecasters.

\subsection{Gaming arithmetic average relative scores}
\label{subsec:faming_arithmetic}

Replacing $S$ with the relative score $\relS$ in \eqref{eq:joint_problem_consistent} yields the decision problem
\begin{equation} \label{eq:minimization_problem_joint_relative_score}
         \min_{\vect{x}}\myE_{\vect{G}}[\mrelS_{\vect{b}}(\vect{x}, \vect{Y})] = \min_{\vect{x}} \myE_{\vect{G}}\left[ \frac 1 n \sum_{i=1}^{n} \relS_{b_i}(x_i, Y_i)\right]
\end{equation}
for the arithmetic average relative score $\mrelS$.
As in \eqref{eq:indiv_problem_consistent}, the problem reduces to $n$ individual decision problems
$
    \min_{x}  \mathbb{E}_{\distr{G}_i}\left[\relS_{b}(x, Y_i)\right]
$ by linearity of expectations.
We now analyse a single instance of the individual problem 
\begin{equation} \label{eq:minimization_problem_oneshot_relative_score}
    \min_{x}  \mathbb{E}_{\distr{G}}\left[\relS_{b}(x, Y)\right],
\end{equation}
tacitly omitting the index $i$ in what follows. Proposition \ref{proposition:infinite} already shows that relative scores for point forecasts such as $\relS[\AE]$ or $\relS[\SE]$ incentivise the forecaster to discard their actual belief and simply echo the baseline forecast.
Thus, no informative property of $G$ is elicited, but the degenerate functional $T(F) = b$ that maps any distribution to the baseline.
This distortion of incentives is not limited to point forecasts.
\cite{murphy1973} shows how to hedge categorical probability distributions against relative scores based on the (multi-category) Brier score. We briefly revisit \citeauthor{murphy1973}'s findings in the special case of binary probability forecasts before providing a general result.

\begin{example}
\label{examples:binary}
    In the case of a binary target $Y \in \{0,1\}$, the forecaster's belief $G$ is characterised by the probability $p_G = G(Y = 1)$. Suppose forecasts are evaluated using the relative version $\relS[\BS]$ of the Brier score \eqref{eq:Brier_score} and its arithmetic average $\mrelS[\BS]$. Given the baseline probability $p_B$, the forecaster solves \eqref{eq:minimization_problem_oneshot_relative_score} by issuing the hedged probability forecast
    \begin{equation} \label{eq:Murphy_individual}
        p_F = \frac{p_G}{p_G + (1-p_G) \times \frac{(p_B-1)^2}{p_B^2}}.
    \end{equation}
    The left panel of Figure  \ref{fig:binaryexample} illustrates how hedged forecasts differ from genuine beliefs for various baseline probabilities. When $p_B = 0.5$, the baseline score is constant and no hedging occurs. However, when $p_B \neq 0.5$, the hedged probabilities are drawn towards the mode of the baseline distribution, and more strongly so if $p_B$ is further away from 0.5. The right panel of Figure \ref{fig:binaryexample} shows considerable improvements in expected relative scores when issuing hedged forecasts instead of genuine beliefs.

    \begin{figure}[t]
        \centering
        \includegraphics[width=0.49\linewidth,page = 1]{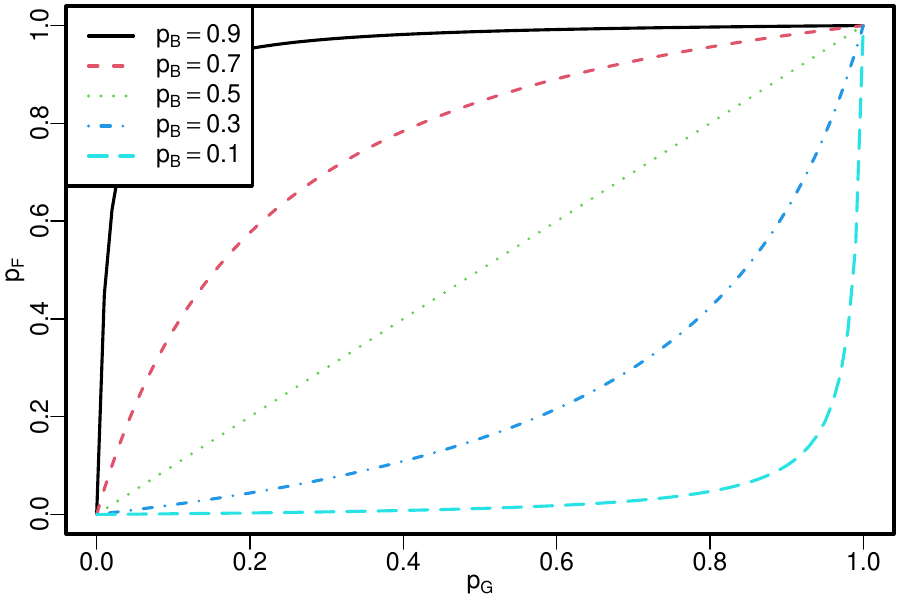}
        \includegraphics[width=0.49\linewidth,page = 2]{figs/ex_binary.pdf}
        \caption{Hedged probability forecasts $p_\distr{F}$ (left) and expected scores of both honest and hedged forecasts (right) against belief probabilities $p_\distr{G}$ for various baseline forecasts $p_\distr{B}$ in the case of a binary target variable under the relative Brier score discussed in Example \ref{examples:binary}.}
        \label{fig:binaryexample}
    \end{figure}

\end{example}

The following theorem combines characterisations of optimal forecasts for weighted scoring functions \citep[Theorem 5]{gneiting2011} and weighted scoring rules \citep[Theorem 1]{gneitingranjan2011} in a general statement for discrete and continuous forecast settings with arbitrary scoring functions. Notably, \citet{gneiting2011} used this characterisation to study common scoring functions for point forecasts, including the \emph{absolute percentage error} $\APE(x,y) = \frac{\vert x - y \vert}{\vert y \vert} = \relS[\AE]_0(x,y)$, a special case of the relative absolute error.

\begin{theorem}[\citealp{gneiting2011, gneitingranjan2011}]
    \label{thm:weighting}
    Let $S$ be a non-negative scoring function that is consistent for a general functional $T$ defined on a domain $\cF$ of discrete or absolutely continuous probability distributions, and let $w$ be a non-negative weight function. Then, the scoring function $S^{(w)}(x,y) = w(y) S(x,y)$ is consistent for the functional $T^{(w)}$ with $T^{(w)}(G) = 
    T(G^{(w)})$ as long as the distribution $G^{(w)}$ given by either
    \begin{enumerate}
        \item the pmf $g^{(w)}(y) = \frac{w(y)g(y)}{\sum_{\tilde{y}} w(\tilde{y})g(\tilde{y})}$ if $G$ is discrete with pmf $g$, or
        \item the density $g^{(w)}(y) = \frac{w(y)g(y)}{\int w(\tilde{y})g(\tilde{y}) \dd \tilde{y}}$ if $G$ is absolutely continuous with density $g$,
    \end{enumerate}
    is a well-defined element of $\cF$ for all distributions $G \in \cF$.
\end{theorem}

The following corollary characterises the incentives created by arithmetic average relative scores.

\begin{corollary}
\label{cor:hedging_mrel}

Let the non-negative scoring function $S$ be consistent for $T$ as in Theorem \ref{thm:weighting}, and let the weight function $w$ be given by $w(y) = \frac{1}{S(b,y)}$. Assuming that $S(b,Y)$ is finite with positive probability under $G$, define the normalising constant $C(G) = \myE_{Y\sim G} [w(Y)] \in (0,\infty]$.
Then, the decision problem \eqref{eq:minimization_problem_oneshot_relative_score} is solved by
\begin{enumerate}
    \item $T^{(w)}(G) = b$ if $C(G) = \infty$ and the regularity conditions from Proposition \ref{proposition:infinite} are satisfied, and
    \item $T^{(w)}(G) = T(G^{(w)})$ if $C(G) \in (0,\infty)$ and $G^{(w)} \in \cF$.
\end{enumerate}
\end{corollary}

The corollary shows that relative scores generally corrupt the functional $T$ by deriving it from a \emph{hedged} forecast distribution $F = G^{(w)}$ that deviates from the genuine distribution $G$ whenever the baseline score $S(b,Y)$ is not constant. In this case, forecasters are incentivised to move probability mass to regions where the baseline score is low to avoid inflated relative scores, concentrating all probability mass at the baseline in the most extreme case to avoid an infinite relative score.
Thus, individual and arithmetic average relative scores are generally not consistent for the functional $T$ corresponding to the underlying score $S$, and do not ensure honest forecasts for $T$. 
We believe that the corollary covers most (if not all) practically relevant cases. The regularity conditions of Proposition \ref{proposition:infinite} are fairly minor (and can be further relaxed as shown in Appendix \ref{sec:proofs}), ensuring that the score $S(x,y)$ is bounded away from zero in a neighbourhood of the zero baseline score that pushes the normalising constant to infinity. The condition $G^{(w)} \in \cF$ ensures that the functional is well-defined on the renormalised distribution, and the domain $\cF$ can typically be fairly broad.
The corollary generalises \citeauthor{murphy1973}'s formula \eqref{eq:Murphy_individual} for the Brier score to arbitrary scores. We now return to our running example to illustrate hedging of continuous distributions under the CRPS.

\begin{example}\label{example:hedging_normal}
    Consider again the setting from Example \ref{ex:stylized_intro} with $Y = Z + \varepsilon$ and a forecaster with belief distribution $G = \Norm(Z,1)$. Suppose the forecaster is asked to issue a probabilistic forecast $F$ that is to be evaluated with the mean relative CRPS with respect to the baseline $F_B = \Norm(0,2)$.
    A rational forecaster tailors their forecast to the scoring mechanism via Corollary \ref{cor:hedging_mrel} and predicts $F = G^{(w)}$ instead of $G$. Figure \ref{fig:normal} compares the densities of the hedged forecast $\distr{F}$ and the genuine belief $\distr{G}$ given $Z = z$ for multiple values of $z$. Here, the hedged distribution is pulled towards the centre of the baseline distribution $F_B$, which results in a pronounced shift when the centres of the belief distribution and baseline are far apart, and a pronounced increase in sharpness (i.e., concentration) when the centres are close.
    In a simulation of $n = 10,000$ iid forecast--observation pairs from the above data-generating process, the forecaster achieves an average relative CRPS of 0.8605 when forecasting their genuine belief $G$. Forecasting the hedged distribution instead reduces the score to 0.7888.
    In contrast, the collective relative CRPS (and average CRPS) results in scores of 0.7091 (0.5631) and 0.7663 (0.6086), respectively, showing that the hedging deteriorates forecasting performance.
    
    \begin{figure}[t]
        \centering
        \includegraphics[width=0.32\linewidth,page = 1]{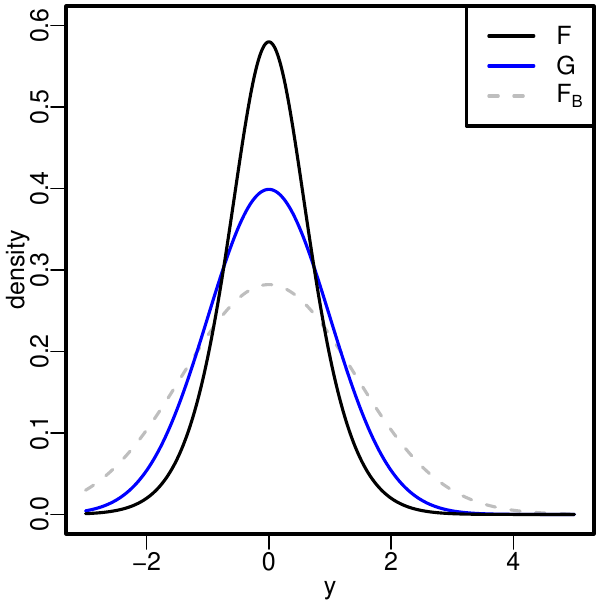}
        \includegraphics[width=0.32\linewidth,page = 2]{figs/ex_normal.pdf}
        \includegraphics[width=0.32\linewidth,page = 3]{figs/ex_normal.pdf}
        \caption{Density of baseline $F_B$, the forecaster's belief $G$, and the hedged forecast $F$ in Example \ref{example:hedging_normal} for $z \in \{0,1,2\}$ (left to right) under the mean relative CRPS.}
        \label{fig:normal}
    \end{figure}
\end{example}

The examples in this section show that gaming average relative scores through dishonest forecasting yields substantial improvements in average relative scores with hedged forecasts that differ strongly from the forecaster's genuine belief.

\subsection{Gaming geometric average relative scores}
\label{subsec:geometric}

When relative scores are aggregated by the geometric average, the decision problem faced by the forecaster changes. 
Replacing $\overline{S}$ with the geometric average relative score $\gmrelS_{\vect{b}}$ in \eqref{eq:joint_problem_consistent} yields the finite-sample decision problem
    \begin{equation*} \label{eq:minimization_geometric_joint}
        \min_{\vect{x}} \myE_{\vect{G}}[\gmrelS_{\vect{b}}(\vect{x}, \vect{Y})] = \min_{\vect{x}} \myE_{\vect{G}}\left[\prod_{i=1}^{n} \relS_{b_i}(x_i, Y_i)^{1/n}\right].
    \end{equation*}
Assuming independence of the target variables $Y_i$, the problem again reduces to $n$ individual \emph{finite-sample} problems of the form
  \begin{equation}
        \min_{x}  \mathbb{E}_{\distr{G}}\left[\relS_{b}(x, Y)^{1/n}\right],
        \label{eq:score_power}
    \end{equation}
where we drop the index $i$ for better readability. In contrast to the previous individual problems \eqref{eq:indiv_problem_consistent} and \eqref{eq:minimization_problem_oneshot_relative_score}, the solution to this problem depends on the sample size $n$.
To see how the optimal prediction behaves in a large sample, we consider the equivalent problem $\min_{x}  \left(\mathbb{E}_{\distr{G}}\left[\relS_{b}(x, Y)^{1/n}\right]\right)^n$.
The following technical lemma, which we prove in Appendix \ref{sec:proofs}, is needed to derive the individual large-sample problem.

\begin{lemma}\label{lemma:geom}
    If the finite sample quantities $g_n^{x,b}$ from Section \ref{subsec:inference_geometric_mean} for fixed forecast and baseline form a uniformly integrable sequence, then we have
    \[
        \lim_{n\rightarrow\infty} \mathbb{E}_{\distr{G}}\left[\relS_{b}(x, Y)^{1/n}\right]^n = \gamma^{x,b}.
    \]
\end{lemma}

Thus, if the sample is sufficiently large, the forecaster may ignore finite sample effects by minimising the population quantity $\gamma^{x,b}$ from Section \ref{subsec:inference_geometric_mean} with deterministic forecast and baseline, which boils down to optimising individual expected log-transformed scores and finding      
\begin{equation} \label{eq:logged_score}
    \argmin_x\myE_{G}[\log S(x,Y)].
\end{equation}
We call this problem the \emph{individual large-sample problem}.

Neither the $n$-th root of the individual relative score in \eqref{eq:score_power} nor the logarithm of a consistent scoring function generally preserve consistency \citep[see][for the latter]{Bosse2023}, and thus geometric averages can be gamed.
While there is no general closed-form solution for the decision problems \eqref{eq:score_power} and \eqref{eq:logged_score}, the concavity of the logarithm downweights large scores relative to small ones, thus incentivising the forecaster to push their prediction closer to the more likely outcomes. We revisit our previous two examples to illustrate that geometric average relative scores may in fact further aggravate hedging.

\textit{Example \ref{examples:binary} (continued)}.
Suppose the binary probability forecasts are now evaluated using the geometric mean relative Brier score $\gmrelS[\BS]_B$. 
Elementary calculus (see Appendix \ref{sec:calculations_for_example}) shows that the expected relative score in the finite-sample problem \eqref{eq:score_power} is concave in $x = p_F$ for $n \geq 2$ and thus the optimum is attained at one of the boundary values 0 or 1. In particular, the solution is
\[
p_F = \begin{cases}
    0,& \text{if } p_G \leq \left(\left(\frac{p_B}{1-p_B}\right)^{2/n} + 1\right)^{-1}, \\
    1,& \text{otherwise.}
\end{cases}
\]
Here, the incentives are extremely distorted and more so than under arithmetic averaging. As the sample size $n$ increases, the decision threshold converges to $\frac{1}{2}$, and thus forecasters are incentivised to ignore any uncertainty in their prediction and predict the mode of the underlying belief distribution instead of the mean in large samples.
In the large-sample problem \eqref{eq:logged_score}, the connection to $p_G$ is entirely lost and predicting $p_F \in \{0,1\}$ leads to an optimum of $-\infty$ as long as $p_G \in (0,1)$.

\begin{figure}[t]
        \centering
        \includegraphics[width=0.32\linewidth,page = 1]{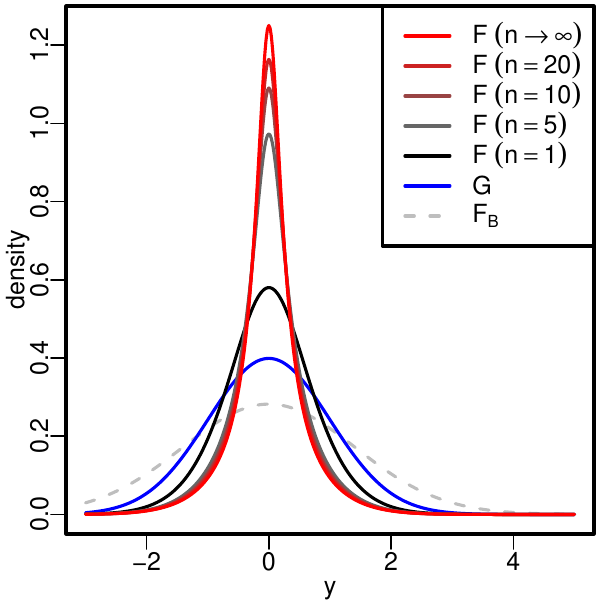}
        \includegraphics[width=0.32\linewidth,page = 2]{figs/ex_normal_geom.pdf}
        \includegraphics[width=0.32\linewidth,page = 3]{figs/ex_normal_geom.pdf}
        \caption{Density of baseline $F_B$, the forecaster's belief $G$, and the hedged forecast $F$ in Example \ref{example:hedging_normal} for $z \in \{0,1,2\}$ (left to right) under the geometric average relative CRPS for multiple sample sizes $n$.}
        \label{fig:normal_geom}
    \end{figure}

\textit{Example \ref{example:hedging_normal} (continued)}.
Now assume that the geometric mean relative CRPS, $\gmrelS[\CRPS]_B$, is used for evaluation. 
We consider the same realisations $Z = z$ as before.
Figure \ref{fig:normal_geom} shows that the hedged density under the geometric average converges to hedging under the log-transformed CRPS as the sample size increases. Interestingly, in large samples hedging results in a much sharper distribution around the genuine mean $z$, and the shift towards the baseline, which is observed under the arithmetic average relative CRPS, quickly vanishes with increasing sample size. Clearly, the hedged distribution becomes more concentrated around the most likely outcome as the sample size increases.

These examples show that the geometric mean relative score distorts forecasters' incentives dramatically and thus is not useful as an evaluation metric.

\subsection{Asymptotic consistency of collective relative scores}
\label{subsec:collective}

When forecasts are scored using the collective relative score, the finite-sample decision problem faced by the forecaster is
\begin{equation} \label{eq:minimization_collective_joint}
            \min_{\vect{x}} \myE_{\vect{G}}[\crelS_{\vect{b}}(\vect{x},\vect{Y})] = \min_{\vect{x}}  \myE_{\vect{G}}\left[\frac{\sum_{i = 1}^n S(x_i,Y_i)}{\sum_{j = 1}^n S(b_j,Y_j)}\right].
\end{equation}
Once more, linearity of expectations (along with a multiplication by $n$) yields $n$ individual finite-sample problems
\begin{equation}\label{eq:indiv_problem_coll}
    \min_{x}  \myE_{\vect{G}}\left[\frac{S(x,Y_i)}{\frac1n\sum_{j = 1}^n S(b_j,Y_j)}\right].
\end{equation}
However, unlike previous individual decision problems, the expectation still depends on the joint belief $\vect{G}$ of the forecaster about the entire evaluation sample at the time of issuing forecast $x_i$.\footnote{In sequential forecast settings, the belief distribution $\vect{G}$ may change at each step $i$, incorporating, for example, information about already realised outcomes.} To derive the individual large-sample problem, the following technical lemma, which we prove in Appendix \ref{sec:proofs}, is needed.

\begin{lemma}\label{lemma:coll}
    Suppose that the target variables $Y_i$ are independent, the sequence $\frac1n \sum_{j = 1}^n S(b_j,Y_j)$ of baseline scores converges almost surely to a constant $s_b > 0$, and the reciprocals $\left(\frac1n \sum_{j = 1}^n S(b_j,Y_j)\right)^{-1}$ are uniformly integrable. Then, we have
    \[
        \lim_{n \rightarrow \infty} \myE_{\vect{G}}\left[\frac{S(x,Y_i)}{\frac1n\sum_{j = 1}^n S(b_j,Y_j)}\right] = \myE_{G_i}\left[S(x,Y_i)\right]/s_b.
    \]
\end{lemma}

By the lemma, taking the limit of the expectation in \eqref{eq:indiv_problem_coll} and dropping the constant $s_b$ yields the individual large-sample problem
\begin{equation}\label{eq:indiv_large_sample_problem_coll}
    \min_x \myE_{G_i} S(x,Y_i),
\end{equation}
which is equivalent to minimising the population quantity $\kappa^{x,b}$ from Section \ref{subsec:inference_collective} with deterministic forecast and baseline.

\begin{remark}
    When the formal uniform integrability assumption in Lemma \ref{lemma:coll} is not satisfied, which is the case if the expectation in \eqref{eq:indiv_problem_coll} is infinite for all $n$ despite a finite expectation in \eqref{eq:indiv_large_sample_problem_coll}, the forecaster may still consider the large-sample problem instead of hedging against an infinite expectation by mirroring the baseline. For example, in discrete settings, the probability of observing an infinite collective score given by \eqref{eq:prob_coll_score_infty} exponentially decays to zero as $n$ grows. In large samples, the forecaster can safely bet that there is no need to protect against such an extremely unlikely event, despite it blowing up the expectation in \eqref{eq:indiv_problem_coll}. Thus, the forecaster may still optimise the large-sample expectation $\kappa^{x,b}$.
\end{remark}

Clearly, \eqref{eq:indiv_large_sample_problem_coll} simply optimises the expectation of the consistent underlying score $S$ as in \eqref{eq:indiv_problem_consistent}, and thus no hedging occurs. The following proposition summarises this finding.

\begin{proposition} \label{prop:asymptotic_consistency_collective}
    Subject to the regularity conditions outlined above, the collective relative score is \emph{asymptotically consistent} in the sense that
    \[
    T(G_i) \in \argmin_x \lim_{n \rightarrow \infty} \myE_{\vect{G}}\left[\frac{S(x,Y_i)}{\frac1n\sum_{j = 1}^n S(b_j,Y_j)}\right],
    \]
    i.e., the genuine belief solves the individual finite-sample problem \eqref{eq:indiv_problem_coll} in the limit.
\end{proposition}

The proposition generalises an observation by \citet[p.~221]{murphy1973}, who noted that the collective relative Brier score is ``approximately strictly proper'' for large $n$. 
In the case $n = 1$, the finite-sample problem \eqref{eq:minimization_collective_joint} reduces to the individual problem \eqref{eq:minimization_problem_oneshot_relative_score}, solutions to which are provided in Corollary \ref{cor:hedging_mrel}.
For $n > 1$, solving the finite-sample problem \eqref{eq:minimization_collective_joint} in general is more involved as the solution depends on the joint belief $\vect{G}$. Weighting scores by the average baseline score still incentivises the forecaster to shift some probability mass towards the baseline; however, the incentives for hedging wear off as the average baseline score stabilises with increasing sample size.

\textit{Example \ref{examples:binary} (continued)}.
\begin{figure}
    \centering
    \includegraphics[width=0.49\textwidth,page = 1]{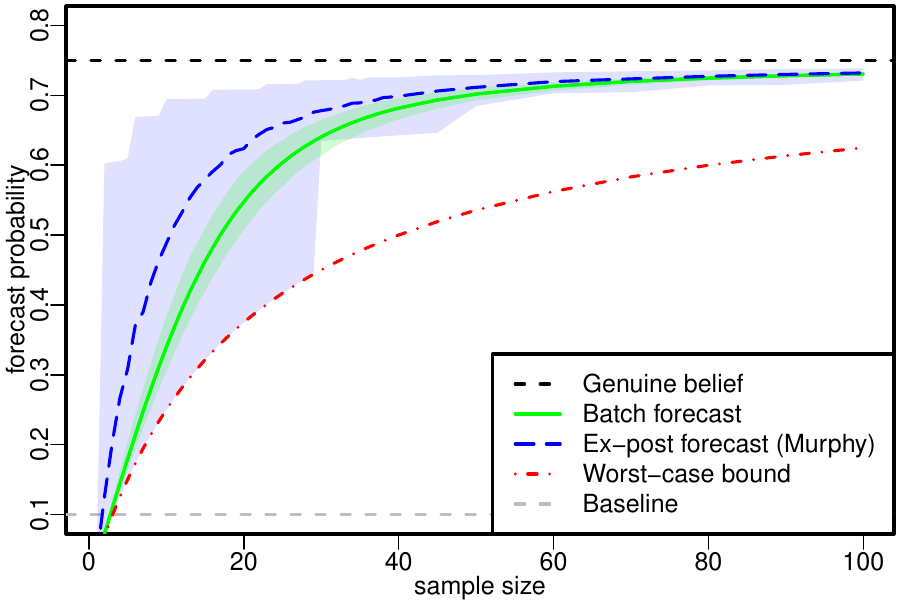}
    \includegraphics[width=0.49\textwidth,page = 2]{figs/ex_binary_coll.pdf}
    \caption{Hedged probability forecasts $p_F$ against sample size $n$ under the genuine belief $p_G = 0.75$ for the two baseline forecasts $p_B = 0.1$ (left) and $p_B = 0.3$ (right) in the case of a binary target variable under the collective relative Brier score discussed in the continuation of Example \ref{examples:binary} in Section \ref{subsec:collective}.}
    \label{fig:binary_coll}
\end{figure}
Suppose the binary probability forecasts are now evaluated by the collective relative Brier score $\crelS[\BS]$. The hedged probability $p_{F_i}$ for outcome $Y_i$ then depends not only on $p_{G_i}$, but on the forecaster's belief $\vect{G}$ about the entire evaluation sample. We consider two complementary scenarios: the \emph{batch} scenario, where the forecaster does not know any of the outcomes $Y_1, \dots, Y_n$, but has belief probabilities $p_{G_1}, \dots , p_{G_n}$ about all of them and assumes (conditional) independence; and the \emph{ex-post} scenario in the spirit of \citet{murphy1973}, where the forecaster has perfect knowledge about the other outcomes $Y_j, j\neq i$. In both cases we fix $p_{G_i} = 0.75$ and draw $p_{G_j}, j \neq i$ independently from a distribution centred around $p_B$ (see the detailed description of the simulation procedure in Appendix \ref{sec:calculations_for_example}).
Figure \ref{fig:binary_coll} shows the behaviour of the hedged probability forecasts $p_{F_i}$ under two different baselines, $p_B = 0.1$ and $p_B = 0.3$. Results are obtained from $N = 1000$ simulation runs.
The green and blue lines show average hedged probability forecasts in the two scenarios, and the corresponding bands show the spread, spanning from the 5\%-quantile to the 95\%-quantile of simulated values. The red line provides a theoretical lower bound for the hedged probability that is also derived in the appendix. The figure illustrates that the hedging wears off quickly with the sample size if the baseline is not too far from 0.5 (right panel), but it can be substantial even for moderate sample sizes when the baseline corresponds to a very imbalanced (skewed) ratio of events ($Y = 1$) to non-events ($Y = 0$), as illustrated in the left panel.

\textit{Example \ref{example:hedging_normal} (continued)}.
\begin{figure}[t]
        \centering
        \includegraphics[width=0.32\linewidth,page = 1]{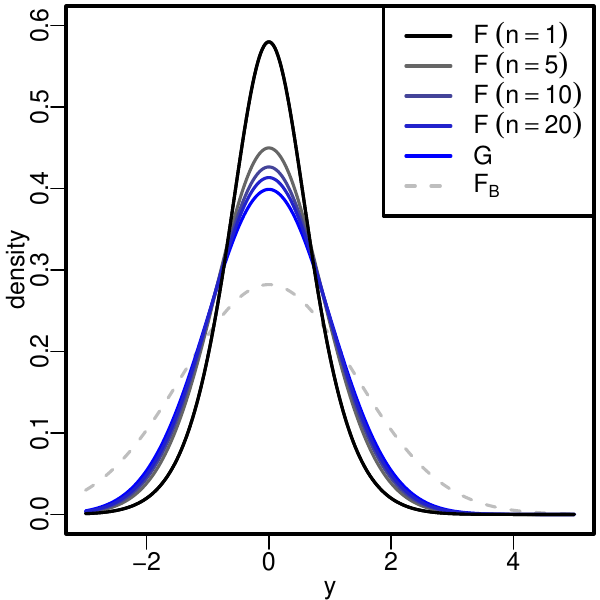}
        \includegraphics[width=0.32\linewidth,page = 2]{figs/ex_normal_coll.pdf}
        \includegraphics[width=0.32\linewidth,page = 3]{figs/ex_normal_coll.pdf}
        \caption{Baseline forecast $F_B$, the forecaster's belief $G$ and the resulting worst-case hedged forecast $F$ in Example \ref{example:hedging_normal} for $z \in \{0,1,2\}$ (left to right) under the collective relative CRPS for multiple sample sizes $n$.}
        \label{fig:normal_coll}
    \end{figure}
Now suppose that the collective relative CRPS, $\crelS[\CRPS]_B$, is used for evaluation. 
As before, Figure \ref{fig:normal_coll} shows hedged densities for some realisations $Z = z$. As in the Brier score example, the precise hedged density depends on the belief $\vect{G}$ about the entire evaluation sample. To avoid tedious simulations, we only show the theoretically worst hedging that may arise at a particular sample size, which bypasses the dependence on the beliefs about other outcomes in our illustration. This worst case is derived in Appendix \ref{sec:calculations_for_example} in analogy to the red lower bound in Figure \ref{fig:binary_coll}. The figure shows that even this most extreme hedged forecast density quickly converges to the genuine belief, thus suggesting that the collective relative CRPS may well be immune to considerable hedging in typical forecast settings at moderate sample sizes. A rigorous mathematical exploration of this claim in more general settings is beyond the scope of the present work.

We conclude that the asymptotic consistency of collective relative scores makes them better suited for forecast comparisons than arithmetic and geometric average relative scores, as it ensures truthful forecasting in large samples. 

\section{Case study: Predictions of DAX returns}
\label{sec:application}

\begin{figure}[t]
    \centering
    \includegraphics[width=0.95\linewidth]{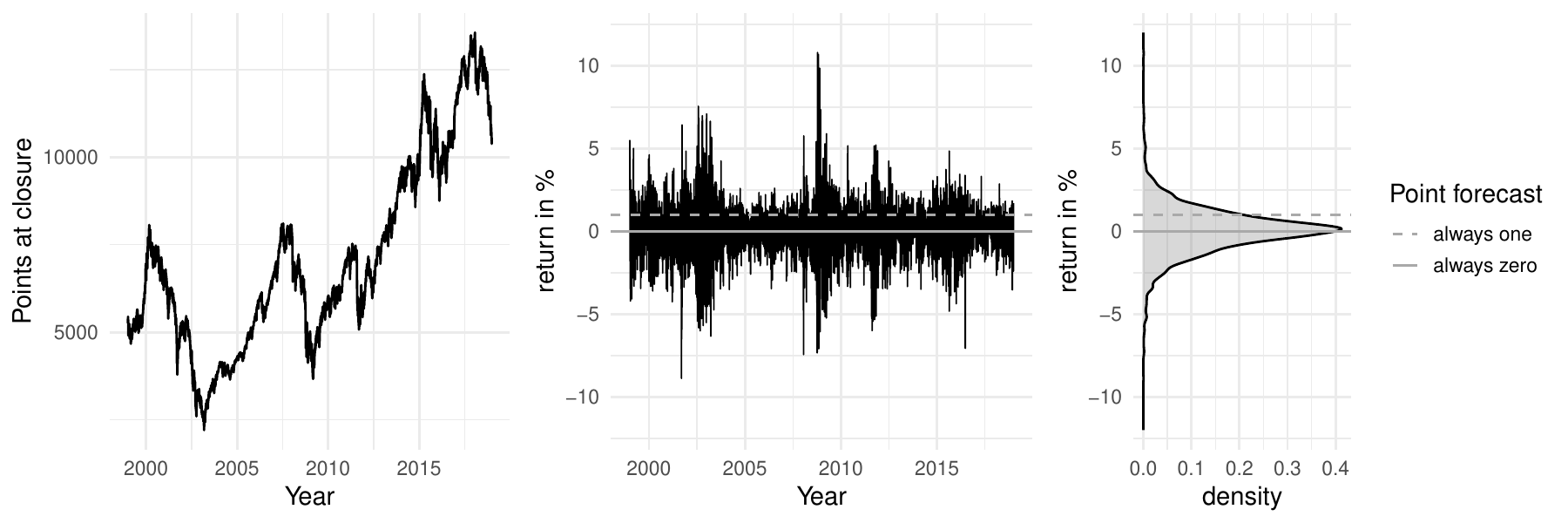}
    \caption{Illustration of DAX data for the period from 1999 to 2018 showing closing values $z_t$ (left), returns $y_t$ (middle), and the empirical distribution (kernel density plot) of the returns (right).}
    \label{fig:dax}
\end{figure}

To illustrate our results in practice, we consider daily values of the German stock market index DAX, denoting the closing value for trading day $t$ by $z_t$.
We aim to predict daily returns on a percentage scale, computed as usual in finance and economics via the log difference approximation of the actual return,
$y_t = 100 \times [\log(z_t) - \log(z_{t - 1})]$.
We consider one-day-ahead forecasts for 5075 trading days from the period 4th of January 1999 to 28th of December 2018. Data for this period are available in the R package \texttt{smoots} \citep{Feng2022}, which in turn sourced them from \textit{Yahoo Finance}. Figure \ref{fig:dax} displays the time series of closing values and log-returns, as well as the overall empirical distribution of the latter.

\subsection{Mean forecasts}

It is well known that forecasting the mean of financial returns is a futile exercise, as there is strong empirical evidence that the mean of financial returns is unpredictable \citep{Welch2007}.
More precisely, returns are zero in (conditional) expectation, which is backed up theoretically by the efficient market hypothesis \citep{Fama1970}. We now compare this well-motivated mean forecasting model, which we call ``always 0'', with a nonsensical alternative of ``always 1'' (implying a yearly growth rate of the stock market of about 1100\%). Both forecasts are highlighted in the middle and right panels of Figure \ref{fig:dax}, and it is clearly visible that ``always 0'' is the more appropriate choice.

\begin{table}[t]
\caption{Comparison of the  ``always 0'' and ``always 1'' models for daily DAX returns during the period 1999 -- 2018 using mean squared error and relative squared errors relative to either model.}
    \centering
\begin{tabular}{cccccccccc}
\toprule
  & & & \multicolumn{3}{c}{\footnotesize with baseline ``always 0''} & & \multicolumn{3}{c}{\footnotesize with baseline ``always 1''} \\
 model & $\overline{\mathsf{SE}}$ & &  $\mrelS[\SE]$ & $\gmrelS[\SE]$ & $\crelS[\SE]$ & & $\mrelS[\SE]$ & $\gmrelS[\SE]$ & $\crelS[\SE]$ \\ 
  \midrule
always zero & 2.182 & & \textcolor{gray}{1} & \textcolor{gray}{1} & \textcolor{gray}{1} & & 2120.789 & 0.434 & 0.692 \\ 
always one & 3.152 & & 5710.989 & 2.306 & 1.445 & & \textcolor{gray}{1} & \textcolor{gray}{1} & \textcolor{gray}{1} \\ 
    \bottomrule
 \end{tabular}

 \label{tab:dax_se}
 \end{table}

Table \ref{tab:dax_se} reports empirical mean squared errors along with the various aggregates of relative squared errors when either model serves as the baseline.
``Always 0'' clearly outperforms ``always 1'' under average $\SE$, geometric mean $\gmrelS[\mathsf{SE}]$ and collective relative squared error $\crelS[\SE]$ (independently of which model serves as the baseline), as it should. However, ``always 0'' fails to obtain a $\mrelS[\SE]$ below one when ``always 1'' serves as the baseline. Indeed, the $\mrelS[\mathsf{SE}]$ of about 2121 seems to imply abysmal performance. The result is reversed when ``always 0'' serves as the baseline, and the resulting $\mrelS[\SE]$ of about 5711 is even more extreme. These large average relative errors are a direct consequence of the infinite expectation in population from Proposition \ref{proposition:infinite}, which can only be avoided by predicting the baseline itself.

\subsection{Probabilistic forecasts}

Probabilistic forecasting of returns is a more meaningful task, as the volatility of return time series is predictable from their own past due to volatility clustering in such series (see Figure \ref{fig:dax}). This observation led to the development of the class of generalised autoregressive conditional heteroskedasticity models (GARCH; \citealp{Bollerslev1986}). In particular, the GARCH(1,1) model has become the workhorse in volatility forecasting, and it is notoriously hard to beat \citep{Hansen2005}. We use a standard version with normal innovations,
$$
y_t \ \mid \ y_{t-1}, y_{t-2},\ldots \ \sim \Norm (0, \sigma^2_t), \quad \sigma^2_t = \alpha + \beta y_{t - 1}^2 + \gamma \sigma^2_{t - 1},
$$
which we fit over a rolling window of 1000 trading days using the R package \texttt{rugarch} \citep{Ghalanos2014}. We compare this GARCH model to a simple \textit{historical} benchmark \citep{Bracher2024}, which fits a normal distribution with mean zero over the same rolling window.

We use the CRPS and related relative scores to assess and compare the performance of both models in Tables \ref{tab:hedging_g_h} and \ref{tab:hedging_h_g}. The GARCH model achieves an average CRPS of 0.750, beating the historical baseline, which averages 0.784. This improvement of 4.4\% (as indicated by the collective relative CRPS) is substantial given that both models predict zero-mean normal distributions that only differ in their variances.
As shown in Table \ref{tab:hedging_g_h}, the GARCH model also beats the historical baseline in terms of arithmetic mean, geometric mean, and collective relative scores. 

As anticipated, the relative scores can be improved further by hedging the GARCH forecasts.
Throughout the application, we use a practical hedging approach that numerically identifies the parameters of the normal distribution that minimise the expected relative score in the individual (large sample) problems \eqref{eq:minimization_problem_oneshot_relative_score} and \eqref{eq:logged_score}, respectively.
Hedging under the arithmetic average relative score results in a substantial improvement of $\mrelS[\CRPS]$ from 0.936 to 0.877. Under geometric averaging, the improvement from 0.912 to 0.805 in $\gmrelS[\CRPS]$ is even larger. Naturally, both hedged forecasts result in an increase in mean CRPS and $\crelS[\CRPS]$. The improvements in relative performance hence do not reflect truly improved predictions, but merely exploit the lack of decision-theoretic consistency. As in the theoretical examples in Section \ref{sec:incentives}, hedging is more pronounced under the geometric mean relative score as indicated by the stronger deterioration of the mean CRPS. In contrast, the asymptotic consistency from Proposition \ref{prop:asymptotic_consistency_collective} of the collective relative score precludes any hedging under $\crelS[\CRPS]$.

\begin{table}[t]
\caption{Performance of the GARCH model relative to the historical baseline before and after hedging.}
\label{tab:hedging_g_h}
\begin{center}
\begin{tabular}{lcccc}
    \toprule
  & & \multicolumn{3}{c}{\footnotesize with historical baseline}\\
 Model & $\overline{\mathsf{CRPS}}$ & $\mrelS[\mathsf{CRPS}]$ & $\gmrelS[\mathsf{CRPS}]$ & $\crelS[\mathsf{CRPS}]$ \\ 
  \midrule
Original GARCH & 0.750 & 0.936 & 0.912 & 0.956 \\ 
Hedged under mRelCRPS & 0.774 & 0.877 & 0.840 & 0.987 \\ 
Hedged under gRelCRPS & 0.809 & 0.889 & 0.805 & 1.031 \\ 
   \bottomrule
\end{tabular}
\end{center}
\end{table}

Table \ref{tab:hedging_h_g} presents analogous results when the historical benchmark is scored against the GARCH model as baseline. In this case, hedging of the historical benchmark under $\mrelS[\CRPS]$ actually leads to an improvement in mean CRPS, as the forecasts are pulled towards the better GARCH baseline. In both cases, hedging leads to disproportionate improvements in the relative scores $\mrelS[\CRPS]$ and $\gmrelS[\CRPS]$ such that the hedged forecasts actually beat the GARCH baseline in the respective relative scores. This is a striking example of the misleading conclusions to which arithmetic and geometric average relative scores can lead: a workhorse model known to perform very well for volatility forecasting can be beaten according to those measures by hedging a naive competitor.

\begin{table}[t]
\caption{Performance of the historical benchmark relative to the GARCH baseline before and after hedging.}
\label{tab:hedging_h_g}
\begin{center}
\begin{tabular}{lcccc}
    \toprule
  & & \multicolumn{3}{c}{\footnotesize performance relative to GARCH}\\
 Model & $\overline{\mathsf{CRPS}}$ & $\mrelS[\mathsf{CRPS}]$ & $\gmrelS[\mathsf{CRPS}]$ & $\crelS[\mathsf{CRPS}]$ \\ 
  \midrule
Original historical  & 0.784 & 1.128 & 1.097 & 1.046 \\ 
Hedged under mRelCRPS & 0.777 & 0.950 & 0.934 & 1.036 \\ 
Hedged under gRelCRPS & 0.813 & 0.955 & 0.915 & 1.084 \\ 
   \bottomrule
\end{tabular}
\end{center}
\end{table}

\begin{figure}[t]
    \centering
    \includegraphics[width=0.8\linewidth]{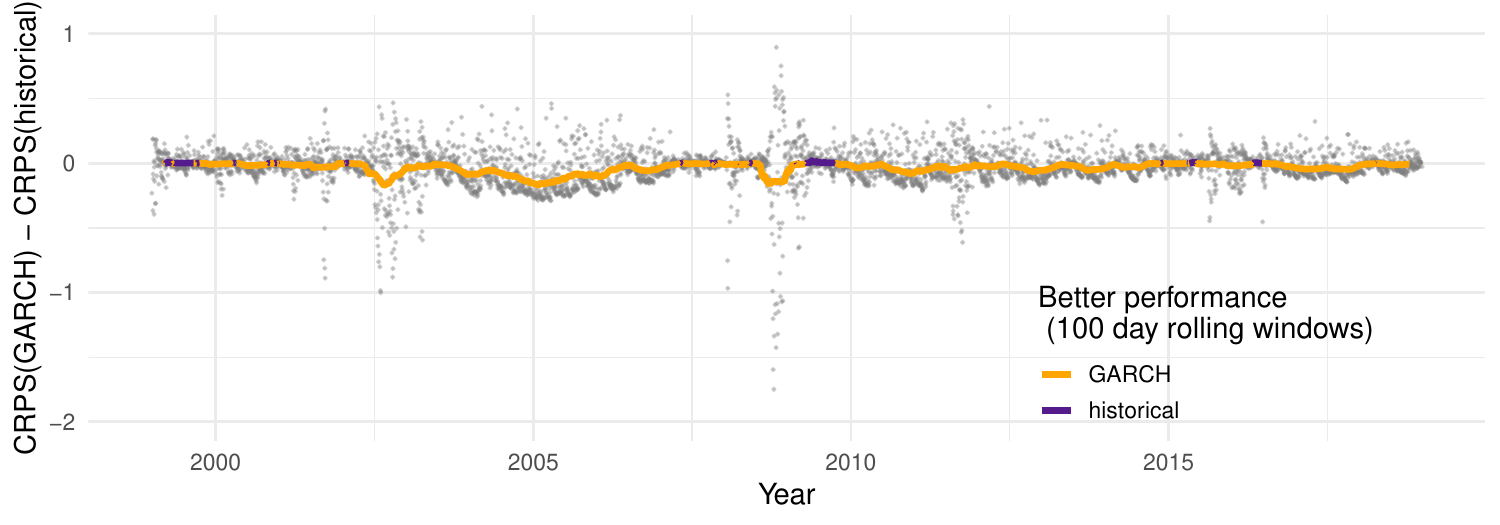} \\ \includegraphics[width=0.8\linewidth]{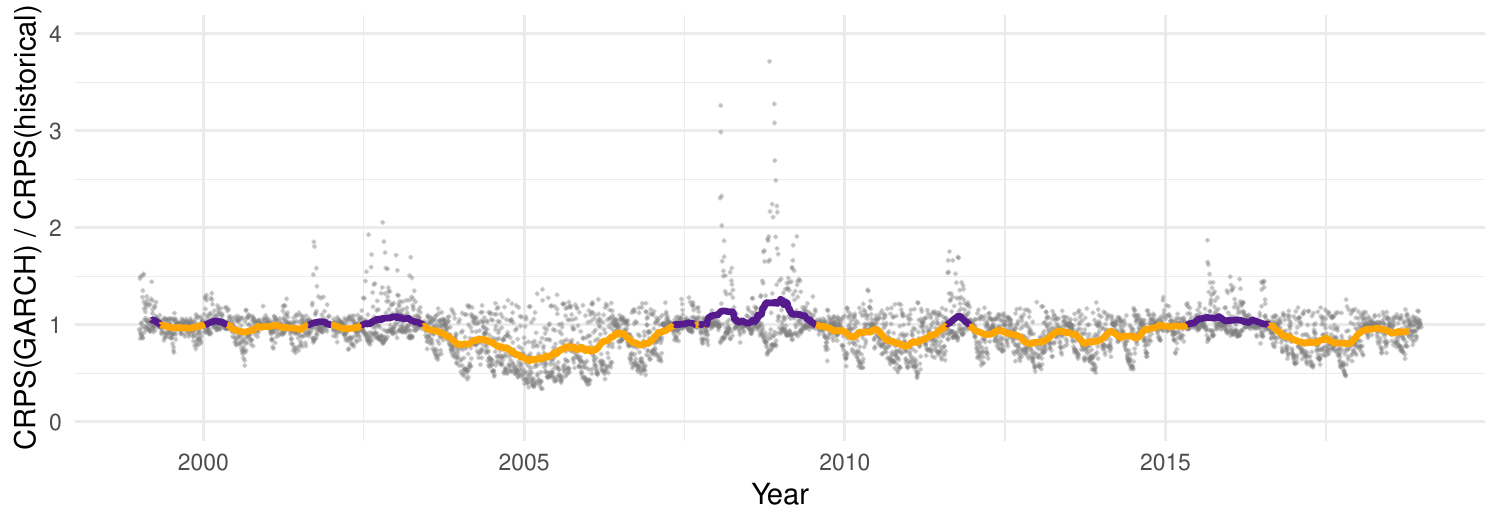}
    \caption{Individual CRPS differences (top) and relative CRPS values (bottom) of the GARCH model relative to the historical baseline together with 100-day rolling averages.}
    \label{fig:crps_plot_dax}
\end{figure}

Finally, we take a closer look at the individual scores.
Figure \ref{fig:crps_plot_dax} displays CRPS differences between both models (top) and relative CRPS values of GARCH against the baseline (bottom). As pointed out in Example \ref{ex:individual_scores}, individual score differences are very noisy and thus should be interpreted with caution.
Nonetheless, clustering of individual score differences can hint at changes in relative performance. Averaging scores over a rolling window may substantiate this intuition (although developing formal inference procedures for local performance is beyond our current scope). To this end, Figure \ref{fig:crps_plot_dax} complements the individual score differences with 100-day rolling averages, which indicate that the GARCH model consistently outperforms the historical benchmark. The rolling average shows that the advantage of the GARCH model is modest during stable market periods, while it is more pronounced during times of high volatility (cf.\ Figure \ref{fig:dax}). These correspond to periods of distress, such as the global financial crisis in 2008. In contrast, the rolling average relative CRPS values convey a different picture: GARCH fails to outperform the historical benchmark during prolonged periods of time, most notably during times of distress. This behaviour shows once again that (averages of) relative scores can be rather misleading and should not be used.

\section{Discussion}
\label{sec:discussion}

In this paper, we provide a critical analysis of relative scores from two complementary perspectives. On the one hand, conceiving forecast scoring as an estimation problem, we argue that arithmetic average relative scores target a flawed estimand, which may drastically favour the baseline model. We show that geometric averages and collective relative scores target estimands that are not skewed in this way, but the corresponding estimators are subject to small-sample biases. On the other hand, we assess the incentives created by the different aggregate measures of relative forecast performance. While arithmetic and geometric mean relative scores encourage \textit{hedging} and hence dishonest forecasting, the collective relative score is asymptotically consistent. Therefore, we recommend avoiding arithmetic and geometric averages of individual relative scores. Instead, collective relative scores should be used to quantify relative performance as long as the evaluation sample is sufficiently large, in agreement with earlier recommendations by \cite{murphy1973}.

Compared to plain average scores, collective relative scores offer two advantages. Firstly, as they express performance relative to a benchmark, they make it easier to judge whether the improvement of one method over another is practically relevant. Secondly, 
they are typically scale-independent and can be compared across series or strata (e.g., locations) with different magnitudes, even when plain average scores would be dominated by series with large magnitude. However, aggregating them across many series requires care. Even for long series, where the finite-sample issues discussed in this paper are negligible, the arithmetic mean of collective relative scores reintroduces the advantage of the baseline at the series level, which could be avoided by the geometric mean over series \citep[as proposed by][]{Davydenko2013}.
We plan to study suitable methods for aggregating collective relative scores across series in future research.

The use of relative scores is often motivated by the desire to give more equal weight to the individual forecast cases in an evaluation sample. This is particularly relevant for scale-dependent scores such as the CRPS or the squared error, whose averages may be dominated by a few cases with large (expected) outcomes. Collective relative scores improve interpretability and can be compared across different series as discussed above, but they do not change the relative weights of the individual cases within a series. Possible remedies include the scaled CRPS \citep{bolin2023} and, for positive-valued targets, scores computed after log-transforming the target variable \citep{Bosse2023} and the QLIKE scoring function \citep{Patton2011}.

Other aggregation modes for relative scores that are occasionally used in the literature are medians \citep{M3} and winsorised means \citep{armstrong1992}. We briefly discuss some properties of median aggregation in Appendix \ref{sec:medianRAE} and find that it suffers from a variety of issues both in terms of statistical properties and incentives. We do not address winsorisation in detail, but emphasise that it cannot overcome the core issues we have identified for arithmetic average relative scores. Moreover, an arbitrary choice needs to be made for the winsorisation threshold, which can have a substantial impact on results.

As mentioned in the introduction, relative scores are sometimes used to monitor forecast performance over time. Individual relative scores are unsuitable for this purpose, both because of their conceptual weaknesses and because they are very noisy. In our application to DAX returns, we instead use simple rolling averages of CRPS differences.
We plan to explore more refined approaches to monitoring local forecast performance in future research.

Throughout the paper, we aim for simplicity and clarity rather than full generality in our assumptions. For example, we often assume independent and identically distributed forecast cases in Section \ref{sec:advantage} and independent outcomes under the forecaster's joint belief in Section \ref{sec:incentives}. Our negative results for arithmetic and geometric average relative scores are established in these simple settings, and naturally the revealed shortcomings cannot be ruled out in more general settings.
Moreover, our result on the hedging of arithmetic average relative scores does not require independence at all.
We conjecture that the asymptotic consistency of collective relative scores carries over to more general settings, including the sequential forecasting of time series as in our case study, as long as a law of large numbers holds for the baseline scores and the baseline scores satisfy suitable integrability conditions.

\section*{Acknowledgements}

We would like to thank Timo Dimitriadis, Tilmann Gneiting, Kaitlyn Johnson, Alexander Jordan, Melanie Schienle, workshop participants at the SWIM Topic Meeting: Evaluating Epidemic Forecasts, and seminar participants at Heidelberg Institute for Theoretical Studies and Goethe University Frankfurt for valuable comments and discussion. Johannes Bracher was supported by the German Research Foundation (DFG), project 512483310.
Sebastian Lerch gratefully acknowledges support by the Vector Stiftung through the Young Investigator Group “Artificial Intelligence for Probabilistic Weather Forecasting”. Johannes Resin gratefully acknowledges support from the Deutsche Forschungsgemeinschaft (DFG, German Research Foundation) via project number 502572912.
The authors thank the Klaus Tschira Foundation for infrastructural support at the Heidelberg Institute for Theoretical Studies (HITS).

\section*{Use of generative AI}

During the preparation of this work, the authors used Claude (Anthropic) and Gemini (Google) for the
following purposes: (i) to assist in writing and debugging the code for the
simulations, figures and the case study; (ii) to review drafts of the manuscript,
including feedback on content and structure, language, notation, the derivations
in the examples and the references;
and (iii) to discuss ideas and possible approaches for some of the proofs. All
proofs were written and verified by the authors. The authors reviewed, tested and
edited all AI-assisted output as needed and take full responsibility for the
content of this article.

\bibliographystyle{chicago}
\bibliography{literature_BLP}

\newpage
\appendix
\section*{Appendix}

\section{Additional details for the examples}
\label{sec:calculations_for_example}

\textit{Example \ref{ex:individual_scores}.} The absolute error of the baseline, $\AE(0,Y) = \vert Y\vert$, follows a half-normal distribution with parameters $\mu = 0$ and $\sigma^2 = 2$, which yields an expected value of $\frac{2}{\sqrt{\pi}}$, while the absolute error of the forecast, $\AE(X,Y) = \vert \varepsilon\vert$, follows a standard half-normal distribution with mean $\frac{\sqrt 2}{\sqrt{\pi}}$. Thus, we obtain the expected absolute error difference
\[
\myE[\AE(0,Y)] - \myE[\AE(X,Y)] = \frac{2}{\sqrt{\pi}} - \frac{\sqrt{2}}{\sqrt{\pi}} \approx 0.330.
\]

\textit{Example \ref{ex:empirical_divergence}.} The relative absolute error 
\[\RAE_0(X, Y) = \frac{|\varepsilon|}{|X + \varepsilon|} = \left\vert\frac{1}{X/\varepsilon + 1}\right\vert \sim \mathrm{FoldedCauchy}\left(0.5, 0.5\right)
\]
follows a folded Cauchy distribution, because the ratio $X/\varepsilon$ of normal variables is Cauchy, adding the constant one gives rise to another Cauchy variable, and the reciprocal of a Cauchy variable is again Cauchy. Thus, the expected relative absolute error is infinite. The parameters of the Cauchy distribution are obtained from \citet[Eq.\ (2)]{McCullagh1992}. The expected geometric average in \eqref{eq:sec} follows from Proposition 2.2 (2) in \citet{Akaoka2023}. To show that $\gammaXB = \frac{1}{\sqrt{2}}$, note that for two half normal random variables $H_1$ and $H_2$ with parameters $\sigma_1$ and $\sigma_2$ it can be shown elementarily that $\myE[\log(H_1)-\log(H_2)]=\log(\frac{\sigma_1}{\sigma_2})$ and plug in the parameters from Example \ref{ex:individual_scores}. To see that $\kappaXB= \frac{1}{\sqrt{2}}$ as well, compute the ratio of the mean absolute errors from Example \ref{ex:individual_scores}.

\textit{Example \ref{examples:binary}.} In the binary setting of the example, the individual finite-sample problem \eqref{eq:score_power} reduces to
\[
    \min_{x \in [0,1]} \underbrace{\left[p_G \frac{(1 - x)^{2/n}}{(1 - p_B)^{2/n}} + (1 - p_G) \frac{x^{2/n}}{p_B^{2/n}}\right]}_{=: J(x)}.
\]
The second derivative of the objective function $J$ w.r.t.\ $x$ is
\[
    \frac{\dd^2 J}{\dd x^2} = \frac2n \left(\frac2n - 1\right) \left[p_G \frac{(1 - x)^{2/n - 2}}{(1 - p_B)^{2/n}} + (1 - p_G) \frac{x^{2/n - 2}}{p_B^{2/n}}\right]~\begin{cases}
        > 0, & \text{if } n = 1, \\
        = 0, & \text{if } n = 2, \\
        < 0, & \text{otherwise,}
    \end{cases}
\]
and thus the objective function is concave for all $n \geq 2$ (and strictly so for $n > 2$) and attains its minimum at the boundary of the interval $[0,1]$. In particular, we obtain
\[
J(0) \leq J(1) \quad \Longleftrightarrow\quad p_G \leq \left(\left(\frac{p_B}{1-p_B}\right)^{2/n} + 1\right)^{-1}
\]
for $n \geq 2$. 

For the simulation of hedging under the collective relative Brier score, we fix the $i$-th belief probability $p_G = p_{G_i} = 0.75$ in each run and draw the other belief probabilities $p_{G_j}, j\neq i$, independently from a Beta distribution with mean $p_B$; in particular, $p_{G_j} \sim \Beta(2, 2 \frac{1 - p_B}{p_B})$. Each simulation run uses a constant baseline $p_B \in \{0.1, 0.3\}$. In both settings, Theorem \ref{thm:weighting} can be applied to obtain the hedged probability $p_F = p_{F_i}$. In the ex-post setting, we obtain the hedged probability
\[
    p_F = \frac{w(1)p_G}{w(1)p_G + w(0)(1-p_G)}\quad\text{with } w(y) = \frac{n}{\sum_{j \neq i} (p_B - y_j)^2 + (p_B - y)^2},
\]
where the $y_j$ are the other known realisations drawn from the $G_j$. In the batch setting, the hedged probability is
\[
    p_F = \frac{w(1)p_G}{w(1)p_G + w(0)(1-p_G)}\quad\text{with } w(y) = \myE_{\vect{G}}\left[\frac{n}{\sum_{j \neq i} (p_B - Y_j)^2 + (p_B - y)^2}\right].
\]
Note that the latter weight function for the batch setting subsumes the former for the ex-post setting, which we obtain by setting $\vect{G}(Y_j = y_j) = 1$.
In the batch setting, the expectation stabilises the hedging, which is more volatile in the ex-post setting as illustrated by the green and blue bands in Figure \ref{fig:binary_coll}. For $p_B < 0.5$, we obtain in both settings that
\begin{align*}
    \frac{w(0)}{w(1)} 
    &= \myE_{\vect{G}}\Bigg[\underbrace{\frac{\sum_{j \neq i} (p_B - Y_j)^2 + (p_B - 1)^2}{\sum_{j \neq i} (p_B - Y_j)^2 + (p_B - 0)^2}}_{\leq \frac{\sum_{j \neq i} (p_B - 0)^2 + (p_B - 1)^2}{\sum_{j \neq i} (p_B - 0)^2 + (p_B - 0)^2}} \cdot \frac{\frac{1}{\sum_{j \neq i} (p_B - Y_j)^2 + (p_B - 1)^2}}{\myE_{\vect{G}}\left[\frac{1}{\sum_{j \neq i} (p_B - Y_j)^2 + (p_B - 1)^2}\right]}\Bigg] \\
    &\leq \frac{\sum_{j \neq i} (p_B - 0)^2 + (p_B - 1)^2}{\sum_{j \neq i} (p_B - 0)^2 + (p_B - 0)^2} 
    = \frac{w_{\text{worst}}(0)}{w_{\text{worst}}(1)},
\end{align*}
where $w_{\text{worst}}(y) = \frac{n}{\sum_{j \neq i} p_B^2 + (p_B - y)^2}$,
and thus 
\[
    p_F = \frac{1}{1 + \frac{w(0)}{w(1)} \frac{(1-p_G)}{p_G}} \geq \frac{1}{1 + \frac{w_{\text{worst}}(0)}{w_{\text{worst}}(1)}\frac{(1-p_G)}{p_G}} =: p_{\text{worst}}.
\]
Therefore, the worst hedging naturally occurs when the other baseline scores are the lowest because the weights differ more. The red dashed line in Figure \ref{fig:binary_coll} corresponds to the lower bound $p_{\text{worst}}$.

\textit{Example \ref{example:hedging_normal}.}
Similar to the above worst-case bound derived in the previous Example \ref{examples:binary}, the hedging is strongest when the baseline scores of the other cases are the lowest. By Theorem \ref{thm:weighting}, the hedged density is given by
\[
    f(y) = \frac{w(y)g(y)}{\int w(z)g(z)\dd z}\quad \text{with } w(y) = \myE_{\vect{G}} \left[\frac{n}{\sum_{j \neq i} \CRPS(F_B, Y_j) + \CRPS(F_B,y)}\right].
\]
We use the total variation distance to quantify the difference between the hedged density and the original belief, which is given by $d(f,g) = \frac12 \int |f(y) - g(y)| \dd y = \sup_{A \in \mathcal{B}(\mathbb{R})} \int_A f(y) - g(y) \dd y$. We now show that worst hedging in total variation distance occurs when all other scores are minimal, i.e., $d(f,g) \leq d(f_\text{worst},g)$, where 
\[f_\text{worst}(y) = \frac{w_{\text{worst}}(y)g(y)}{\int w_{\text{worst}}(z)g(z)\dd z}\quad \text{with } w_{\text{worst}}(y) = \left[\frac{n}{(n-1) \CRPS(F_B, 0) + \CRPS(F_B,y)}\right].\]
The ratio 
\[
\frac{f_\text{worst}(y)}{f(y)} = \frac{\int w(z)g(z)\dd z}{\int w_{\text{worst}}(z)g(z)\dd z} \cdot\frac{1}{\myE_{\vect{G}} \left[\frac{(n-1) \CRPS(F_B, 0) + \CRPS(F_B,y)}{\sum_{j \neq i} \CRPS(F_B, Y_j) + \CRPS(F_B,y)}\right]}
\]
is symmetric around its maximum at $y = 0$ and decreases as $\vert y \vert$ increases (because of the symmetry of the baseline score $\CRPS(F_B,y)$ around its minimum at $y = 0$, which increases in $\vert y \vert$), and thus there exists $r > 0$ such that $f_\text{worst}(y) \geq f(y)$ for $\vert y\vert < r$ and $f_\text{worst}(y) \leq f(y)$ for $\vert y\vert > r$. Because the weight function $w$ is itself symmetric around its maximum at $y = 0$ and decreases as $\vert y \vert$ increases, we have $d(f,g) = \int_{-s}^s f(y) - g(y)\dd y$ for $s = \sup \{y \mid w(y) \geq \int w(z)g(z) \dd z\}$. In the case $r \geq s$, we immediately see that 
\[d(f_\text{worst}, g) \geq \int_{-s}^s f_{\text{worst}}(y) - g(y) \dd y \geq \int_{-s}^s f(y) - g(y) \dd y = d(f,g).\]
On the other hand, in the case $r < s$, we have $f_{\text{worst}} \leq f$ on the complement $\mathbb{R}\setminus [-s,s]$ of the interval $[-s,s]$, and thus
\begin{multline*}
       -d(f_\text{worst},g) \leq -\int_{-s}^s f_{\text{worst}}(y) - g(y) \dd y = \int_{\mathbb{R}\setminus[-s,s]} f_\text{worst}(y) - g(y) \dd y \\
       \leq \int_{\mathbb{R}\setminus[-s,s]} f(y) - g(y) \dd y = -\int_{-s}^s f(y) - g(y) \dd y = -d(f,g)
\end{multline*}
as $\int f(y) - g(y) \dd y = \int f_\text{worst}(y) - g(y) \dd y = 0$.

\section{Proofs}
\label{sec:proofs}

Before turning to the proofs, we briefly recall the mathematical foundations that admit the use of possibly infinite relative scores in our results.
For non-negative random variables $S$ (on some probability space $\Omega$ with probability measure $\mathbb{P}$) taking values on the extended non-negative real half-line $[0,\infty]$, expectations are defined via the usual Lebesgue integral as $\mathbb{E}S = \int S \dd\mathbb{P}$. Dealing with infinite values in this setting is straightforward (see \citealp{Dudley}, Chapter 4) and if we accept infinite expectations, the expectation of any non-negative random variable is well-defined. Subject to the usual conventions --- and limitations --- that apply when dealing with infinite values on the extended real line, most familiar properties of expectations, such as linearity and monotone convergence, still hold for such expectations. In particular, Jensen's inequality still applies as shown here for a lack of readily available reference.

\begin{lemma}[Jensen's inequality]\label{lemma:Jensen}
    Let $S$ be a non-negative random variable possibly taking the value $\infty$ and $f\colon [0,\infty]\rightarrow[0,\infty]$ a convex (measurable) function. Then the inequality $\mathbb{E}f(S) \geq f(\mathbb{E}S)$ holds. If $\myE S < \infty$ is finite, the function $f$ is strictly convex, and $S$ is not almost surely constant, then the inequality is strict as long as $\myP(S \neq \myE S) > 0$.
\end{lemma}

\begin{proof}
    If the left-hand side is infinite, the inequality trivially holds (and is strict if $\myE S < \infty$ is finite). Suppose $\mathbb{E}f(S) < \infty$. Then $\mathbb{P}(f(S) = \infty) = 0$ and as long as $\mathbb{P}(S = \infty) = 0$ also holds, the usual Jensen inequality (e.g., \citealp{Dudley}, 10.2.6) can be applied (to an almost surely equal real-valued random variable $S'$ with $f(S')$ real-valued) to yield the desired inequality, and the usual strict version of Jensen's inequality \citep[e.g.,][Section 10.2, Problem 14]{Dudley} yields a strict inequality if the function $f$ is strictly convex and $S$ is not almost surely constant.
    
    If, on the other hand, $\mathbb{P}(S = \infty) > 0$, then $\mathbb{E}S = \infty$. By convexity, either $f(\infty) = \infty$ or $f(\infty) \leq \inf_{x \in [0,\infty)} f(x)$, because for each $x \in [0,\infty),\lambda \in (0,1)$, we have $f(\infty) = f(\lambda x + (1-\lambda) \infty) \leq \lambda f(x) + (1-\lambda) f(\infty)$, which implies $f(\infty) \leq f(x)$ as long as $f(\infty) < \infty$. As $\mathbb{E}f(S) < \infty$, we have $f(\infty) \leq \inf_{x \in [0,\infty)} f(x)$, i.e., $f(\mathbb{E}S) = f(\infty) \leq f(x)$ for all $x \in [0,\infty]$ yields the desired inequality in expectation $f(\mathbb{E}S) = \mathbb{E} f(\mathbb{E}S) \leq \mathbb{E}f(S)$ (by \citealp{Dudley}, Lemma 4.1.9).
\end{proof}

We now turn to proving the results from the main text. To prove Proposition \ref{proposition:infinite}, we prove the following more general statement. As noted by \citet{Piegorsch1985}, the first negative moment of a random variable does not exist if the density is positive at 0, which yields the nontrivial part (b) of the proposition, for which we provide a detailed proof in what follows.

\begin{proposition}\label{proposition:extended}
    Let the target variable $Y \sim G$ follow a mixture $G$ of a discrete and an absolutely continuous distribution with pmf $p_G$ for the discrete part and density $g$ for the absolutely continuous part such that the probability of any Borel event $A\subset \mathbb{R}$ is given by $G(A) = \alpha\sum_{y \in A \colon p_G(y) > 0} p_G(y) + (1-\alpha)\int_A g(y) \dd y$ for a fixed mixing weight $\alpha \in [0,1]$.
    Let $S$ be a non-negative scoring function for point predictions such that $S(x,y) = 0$ if, and only if, $x = y$.
    Suppose the baseline $b$ is such that
    \begin{enumerate}
        \item $G(\{b\}) = \alpha\, p_G(b) > 0$, or
        \item $\alpha\, g(b) > 0$, 
        \begin{enumerate}[label = (\roman*)]
            \item the function $y \mapsto S(x,y)$ is monotonically decreasing on $(-\infty,x)$ and monotonically increasing on $(x,\infty)$ for any $x$,
        \end{enumerate}
        and there exist positive numbers $c,L,\varepsilon > 0$ such that the conditions
            \begin{enumerate}[label = (\roman*), resume]
                \item $S(b,y) \leq L\vert y-b\vert$ and
                \item $\alpha\, g(y) \geq c$
            \end{enumerate} 
            hold for all $y$ in the neighbourhood $N_\varepsilon(b) = (b-\varepsilon,b+\varepsilon)$ of $b$.
    \end{enumerate}
    Then the expected relative score of a point prediction $x$ with respect to the baseline $b$ is given by
    \[
        \myE_{Y\sim G} [\relS_b(x,Y)] = \begin{cases}
            1,& \text{if } x = b,\\
            \infty,& \text{otherwise.}
        \end{cases}
    \]
\end{proposition}

\begin{proof}
    By definition of the relative score, we have $\relS_b(b,y) = 1$ for all $y$, thus $\mathbb{E}_G \relS_b(x,Y) = 1$ holds without exception if $x = b$.

    Let $x \neq b$. 
    In the case of a positive probability $p_G(b) > 0$ at the baseline, the statement is obvious, as
    \[\mathbb{E}_G[\relS_b(x,Y)] \geq \alpha p_G(b)\, \relS_b(x,b) = \infty.\]
    Suppose the assumptions in (b) are satisfied and choose $\varepsilon > 0$ satisfying (ii) and (iii) such that $\varepsilon < \vert b-x\vert$. Due to the monotonicity assumption (i), there exists a positive lower bound $d > 0$ for $S(x,y)$ if $y \in N_\varepsilon(b)$, in particular, $d = S(x,b+ \varepsilon \frac{x-b}{\vert x-b\vert})$. Then
    \begin{align*}
        \mathbb{E}_G [\relS_b(x,Y)] 
        &\geq \alpha\int_{-\infty}^\infty \frac{S(x,y)}{S(b,y)} g(y) \dd y 
        \geq \alpha\int_{b}^{b+\varepsilon} \frac{S(x,y)}{S(b,y)} g(y) \dd y \\
        &\overset{\text{(i)}}{\geq} \alpha\int_{b}^{b+\varepsilon} \frac{d}{S(b,y)} g(y) \dd y
        \overset{\text{(iii)}}{\geq} \int_{b}^{b+\varepsilon} \frac{d}{S(b,y)} c \dd y
        \overset{\text{(ii)}}{\geq} \int_b^{b+\varepsilon} \frac{cd}{L(y-b)} \dd y \\
        & = \int_0^{\varepsilon} \frac{cd}{Ly} \dd y
        = \frac{cd}{L} \left(\log(\varepsilon) - \lim_{y \rightarrow 0+} \log(y)\right) = \infty. \qedhere
\end{align*}
\end{proof}

 We proceed with the proofs of Propositions \ref{proposition:expectations}--\ref{proposition:collective}.
 
\begin{proof}[Proof of Proposition \ref{proposition:expectations}]
    Part (a) follows directly from the strong law of large numbers \citep[e.g.,][Theorem 8.3.5]{Dudley}.
    Part (b) is a trivial consequence of the linearity of expectation.
    Finally, part (c) follows directly from Jensen's inequality (Lemma \ref{lemma:Jensen}), which yields
\[
        \muXB = \mathbb{E}\left[\relS_B(X,Y)\right] = \mathbb{E}\left[\relS_X(B,Y)^{-1}\right] \geq \mathbb{E}\left[\relS_X(B,Y)\right]^{-1} = 1/\muBX,
\]
with strict inequality if $\relS_B(X,Y)$ is not constant almost surely.
\end{proof}

\begin{proof}[Proof of Proposition \ref{proposition:geometric}]
    Note that the expectation 
    \[\myE[\log( \relS_B(X,Y))] = \myE[\log(S(X,Y))] - \myE[\log(S(B,Y))]\]
    exists and is finite, and thus part (a) follows from the strong law of large numbers, see \citet[Eq.\ (1)]{Pakes1999}.
    Part (b) directly follows from \citet[Eq.\ (3)]{Pakes1999}. Finally, we clearly have $\gammaXB = 1/\gammaBX$ by definition, and the inequality again follows directly from Jensen's inequality.
\end{proof}

\begin{proof}[Proof of Proposition \ref{proposition:collective}]
    Part (a) follows directly from Slutsky's theorem and the strong law of large numbers. 
    Part (b) is obtained by simply subtracting $\myE(S(X,Y))\myE(1/S(B,Y))$ on both sides of the first displayed inequality.
    Part (c) again directly follows from Jensen's inequality and the definition of the population quantity $\kappaXB$.
\end{proof}

\begin{proof}[Proof of Lemma \ref{lemma:geom}]
Let $\widetilde{Y}_j$ be iid copies of $Y$. Then, the quantity $g_n^{x,b} = \prod_j \relS_b(x,\widetilde{Y}_j)^{1/n}$ converges to $\gamma^{x,b}$ almost surely by Proposition \ref{proposition:geometric}. Uniform integrability of the sequence $g_n^{x,b}$ yields convergence in expectation
\[
        \mathbb{E}_{\distr{G}}\left[\relS_{b}(x, Y)^{1/n}\right]^n = \mathbb{E}_{\distr{G}}\left[\prod_{j = 1}^n\relS_{b}(x, \widetilde{Y}_j)^{1/n}\right] = \mathbb{E}_{\distr{G}} \left[g_n^{x,b}\right] \rightarrow \gamma^{x,b}.
\]
\end{proof}

\begin{proof}[Proof of Lemma \ref{lemma:coll}]
    Assuming independent target variables $Y_i$ and a strong law of large numbers for the baseline scores (i.e., $\frac{1}{n} \sum_{j = 1}^n S(b_j,Y_j) \rightarrow s_b$), we obtain
    \begin{align*}
        \myE_{\vect{G}}\left[\frac{S(x,Y_i)}{\frac1n\sum_{j = 1}^n S(b_j,Y_j)}\right] &\leq \myE_{\vect{G}}\left[\frac{S(x,Y_i)}{\frac1n\sum_{j 
        \neq i} S(b_j,Y_j)}\right] \\
        &= \myE_{G_i}[S(x,Y_i)] \cdot \myE_{\vect{G}}\left[\frac{1}{\frac1n\sum_{j 
        \neq i} S(b_j,Y_j)}\right] \rightarrow \myE_{G_i}[S(x,Y_i)]/s_b,
    \end{align*}
    where we tacitly used the uniform integrability of the reciprocals $\left(\frac{1}{n} \sum_{j \neq i} S(b_j,Y_j)\right)^{-1}$ (which is satisfied, for example, if baseline scores are bounded away from zero) in the last step. By Fatou's lemma, we have
    \[
        \liminf_{n \rightarrow\infty } \myE_{\vect{G}}\left[\frac{S(x,Y_i)}{\frac1n\sum_{j = 1}^n S(b_j,Y_j)}\right] \geq \myE_{\vect{G}}\left[\liminf_{n \rightarrow\infty }\frac{S(x,Y_i)}{\frac1n\sum_{j = 1}^n S(b_j,Y_j)}\right] = \myE_{G_i}\left[S(x,Y_i)\right]/s_b.
    \]
    Thus, we conclude that
    \[
        \lim_{n \rightarrow \infty} \myE_{\vect{G}}\left[\frac{S(x,Y_i)}{\frac1n\sum_{j = 1}^n S(b_j,Y_j)}\right] = \myE_{G_i}\left[S(x,Y_i)\right]/s_b.\qedhere
    \]
\end{proof}

\section{Problems with median relative scores}
\label{sec:medianRAE}

Sometimes, the median is used to aggregate relative scores, especially relative absolute errors \citep[e.g.,][]{M3}. Here, we illustrate the problematic behaviour of this scoring mechanism along the lines of the main manuscript.

\subsection{Statistical properties}

In the prediction space setting, the usual properties of medians imply that the sample median $\mathrm{Med}\{\relS_{b_1}(x_1, y_1), \dots, \relS_{b_n}(x_n, y_n)\}$ is a consistent, though not unbiased, estimator of the population quantity $\mathrm{Med}[\relS_B(X, Y)]$.
For ease of exposition, we restrict to the case of unique population and empirical medians (the latter being the case for odd sample sizes $n$).
Then, the population quantity satisfies
$$
\mathrm{Med} [\relS_B(X, Y)] = 1/\mathrm{Med} [\relS_X(B, Y)],
$$
as the median operator and strictly monotonic transformations can be interchanged,
while Jensen's inequality implies the inequality
$$
\mathbb{E}[\mathrm{Med}\{\relS_{B_1}(X_1, Y_1), \dots, \relS_{B_n}(X_n, Y_n)\}] \geq \frac{1}{\mathbb{E}[\mathrm{Med}\{\relS_{X_1}(B_1, Y_1), \dots, \relS_{X_n}(B_n, Y_n)\}]}.
$$
This resembles properties of the geometric average (cf.\ Proposition \ref{proposition:geometric}). However, in contrast to the geometric average, the estimand $\mathrm{Med} [\relS_B(X, Y)]$ suffers from a certain incoherence that is illustrated by the following example.

\begin{example}
Consider the point forecast setting of Example \ref{ex:stylized_intro}. We now compare two forecasters who issue predictions $X = Z$ and $\widetilde{X} = Z + \text{sgn}(Z) \times 0.3$, respectively, using the median relative absolute error. Via numerical simulation, we obtain the following population quantities:
\begin{gather*}
\mathrm{Med}[\relS_b(X, Y)]  \approx 0.71, \qquad
\mathrm{Med}[\relS_b(\widetilde{X}, Y)] \approx 0.64, \\
\mathrm{Med}[\relS_X(\widetilde{X}, Y)] = \frac{1}{\mathrm{Med}[\relS_{\widetilde{X}}(X, Y)]} \approx 1.19.
\end{gather*}
From a comparison of $X$ and $\widetilde{X}$ relative to the baseline $b = 0$, we would conclude that $\widetilde{X}$ is superior to $X$. However, when we compare these forecasts directly using either one as the baseline, the conclusion is reversed.
\label{example:med_rel_ae1}
\end{example}

The rankings implied by the median relative score thus depend on the choice of the baseline even at the population level.

\subsection{Incentives}
\label{subsec:incentives_med}

When forecasts are scored using the median relative score, the forecaster faces the finite-sample problem from \eqref{eq:minimization_problem_joint_relative_score} with the arithmetic average replaced by the median, which yields
\begin{equation}\label{eq:joint_problem_median}
    \min_{\vect{x}} \myE_{\vect{G}}\left[\Med \{\relS_{b_1}(x_1,Y_1), \dots, \relS_{b_n}(x_n,Y_n)\}\right].
\end{equation}
Here, the problem cannot be reduced to $n$ individual problems, because of the nonlinearity of the median aggregation. While studying this problem and its large-sample behaviour in detail is beyond the scope of this appendix, we provide a simple example to illustrate that median relative scores generally distort incentives even in large samples.

\begin{example}
We consider a binary target $Y$ as in Example \ref{examples:binary}, where the forecaster is now evaluated by the median relative Brier score relative to the marginal event probability $p_B$. Suppose the forecaster believes the $Y_1,\dots,Y_n$ to be iid with $p_G = p_{G_i}$ without any information about individual instances beyond a constant baseline $p_B = p_{B_i}$.
The relative Brier score only takes the values
\[
    \relS[\BS]_{p_B}(p_F,y) = \begin{cases}
        p_F^2 / p_B^2,& \text{if } y = 0, \\
        (1 - p_F)^2 / (1 - p_B)^2,& \text{otherwise}.
    \end{cases}
\]
Thus, the median corresponds to the majority score among the $n$ individual relative scores in problem \eqref{eq:joint_problem_median}, which reduces to
\[
    \min_{p_F} \vect{G}\left(\textstyle\sum_i Y_i > n/2\right) (1 - p_F)^2 / (1 - p_B)^2 +  (1 - \vect{G}\left(\textstyle\sum_i Y_i > n/2\right)) p_F^2 / p_B^2
\]
for odd $n$. Here, the sum $\sum_i Y_i$ follows a binomial distribution with parameters $n$ and $p_G$, and with $c_n = \vect{G}\left(\textstyle\sum_i Y_i > n/2\right)$, the solution to this problem is $p_F = \frac{c_n p_B^2}{c_n p_B^2 + (1-c_n)(1-p_B)^2}$, which coincides with the hedged forecast under arithmetic averaging in \eqref{eq:Murphy_individual} for $n = 1$. As $n$ grows, the probability $c_n$ converges to 0 if $p_G < 0.5$, and it converges to 1 if $p_G > 0.5$. Thus, as long as $p_G \neq 0.5$, the optimal strategy in large samples is to predict the mode of the belief distribution, 
\[
    \lim_{n \rightarrow \infty} p_F = \begin{cases}
        0,&\text{if } p_G < 0.5, \\
        1,&\text{if } p_G > 0.5,
    \end{cases}
\]
instead of the true belief, and thus omit any uncertainty, which yields a median score of $\BS(0,0) = \BS(1,1) = 0$ with high probability. Notably, this issue is not limited to the relative Brier score and also occurs with median aggregation of the Brier score, which is easily seen by setting $p_B = 0.5$ in the above as $\BS = \frac14\relS[\BS]_{0.5}$.
\end{example}

\begin{example}
Example \ref{example:med_rel_ae1} also demonstrates that in the long run, a forecaster has an incentive to predict $\widetilde{X} = Z + \text{sgn}(Z) \times 0.3$ rather than $X = Z$ if $b = 0$ serves as the baseline (even though this strategy could certainly be improved upon further). The median relative absolute error hence fails to elicit the median (or mean) of the forecaster's genuine belief $G = \Norm(Z,1)$.
\end{example}

\end{document}